\documentclass[a4paper,11pt]{article}
\pdfoutput=1
\usepackage[utf8]{inputenc}
\usepackage[T1]{fontenc}
\usepackage[left=2cm,right=2cm,top=2cm,bottom=2cm]{geometry}
\usepackage{lmodern}
\usepackage{amsmath,amssymb,bm}
\usepackage{booktabs,tabularx}
\usepackage{placeins}
\usepackage{graphicx}
\usepackage[font=small,labelfont=bf,skip=6pt]{caption}
\usepackage{url}
\usepackage{xcolor}
\usepackage{float}
\usepackage{comment}
\usepackage{orcidlink}          % loads hyperref
\usepackage{cleveref}           % after hyperref
\crefname{figure}{Fig.}{Figs.}
\crefname{section}{Sec.}{Secs.}
\crefname{table}{Table}{Tables}
\Crefname{figure}{Figure}{Figures}
\Crefname{section}{Section}{Sections}
\Crefname{table}{Table}{Tables}
\Crefname{equation}{Equation}{Equations}
\crefname{equation}{Eq.}{Eqs.}

\hypersetup{hidelinks}
\graphicspath{{figures/}}
\newcommand{\be}{\begin{equation}}
\newcommand{\ee}{\end{equation}}

\newcommand{\email}[1]{%
  \href{mailto:#1}{\textcolor{blue}{\texttt{#1}}}}

\hypersetup{colorlinks=true,linkcolor=blue,citecolor=blue,urlcolor=black,
            filecolor=black,linktoc=page,pdfborder={0 0 0}}
\makeatletter
\renewcommand*{\fnum@figure}{\figurename\nobreakspace\textcolor{blue}{\thefigure}}
\renewcommand*{\fnum@table}{\tablename\nobreakspace\textcolor{blue}{\thetable}}
\renewcommand*{\@biblabel}[1]{\textcolor{blue}{[#1]}}
\let\AIoriginalmaketag\maketag@@@
\makeatother

\numberwithin{equation}{section}
\newcommand{\hatv}[1]{\hat{\bm{#1}}}

\newcommand{\sinc}{\operatorname{sinc}}

\renewcommand{\epsilon}{\varepsilon}
\newcommand{\dphi}{\delta\phi}
\newcommand{\dphiend}{\delta\phi_{\rm end}}
\newcommand{\kh}{\hat{\bm k}}
\newcommand{\uh}{\hat{\bm u}}

\newcommand{\tobs}{t_{\rm obs}}
\newcommand{\keff}{k_{\rm eff}}

\newcommand{\orc}[1]{\,\orcidlink{#1}}
\newcommand{\aff}[1]{\textsuperscript{#1}}

\begin{document}

%\preprintno{PREPRINT-NUMBER}

\begin{center}
  \vspace{0.75em}
  {\fontsize{17}{20}\selectfont\bfseries
   Atom Interferometry: Gravitational-Wave
   Background and Cosmological Chirality\par}
  \vspace{1.25em}
  {\large
   S.~Shalamberidze\aff{1,2},
   A.~Maleknejad\aff{3}\orc{0000-0002-1019-8781},
   D.~E.~Kharzeev\aff{2,4}\orc{0000-0002-3811-6952}
   \par}
  \vspace{1.2em}
  {\small
   \aff{1}~Department of Physics and Astronomy, Stony Brook University,
   Stony Brook, New York 11794, USA\\
   \aff{2}~Brookhaven National Laboratory, Upton, New York 11973, USA\\
   \aff{3}~ Department of Physics,
   Swansea University, Singleton Park, Swansea SA2 8PP, United Kingdom\\
   \aff{4}~Department of Physics, University of Connecticut,
   Storrs, Connecticut 06269, USA\par}
  \vspace{0.8em}
  {\small E-mail: \email{sshalambe@bnl.gov}, \email{Azadeh.Maleknejad@swansea.ac.uk},
   \email{dmitri.kharzeev@uconn.edu}\par}
\end{center}
\vspace{1em}

\begin{abstract}

Isotropic circular polarization of the gravitational-wave background offers a clean and valuable probe of fundamental physics imprinted by parity violation in the early Universe, as astrophysical populations produce no net Stokes~$V$ on average. We consider networks of terrestrial cold-atom interferometers, spanning operating, planned, and proposed facilities, to identify the detector geometries and network configurations sensitive to isotropic Stokes~$V$. We compute the sensitivity of terrestrial detector pairs to the isotropic intensity (Stokes~$I$) and circular polarization (Stokes~$V$) of the background, comparing configurations drawn from AION-100, MAGIS-100, AICE, AION-km, MAGIS-km, ZAIGA, and ELGAR. The Stokes~$V$ overlap is proportional to the scalar triple product $(\hatv{u}_a\times\hatv{u}_b)\cdot\Delta\hat{\bm{x}}$. Vertical--vertical pairs are blind to isotropic~$V$ because their radial baselines and separation vector lie in a common plane.  A suitably oriented baseline with a horizontal component breaks this coplanarity and gives the pair the handedness needed to probe isotropic~$V$. We account for atom shot noise and seismic gravity-gradient noise (GGN) from Rayleigh waves in our sensitivity forecasts. For the nominal 100\,m-scale configurations, AICE--ZAIGA gives the best shot-noise sensitivities to both intensity ($h^2\Omega_I\simeq6\times10^{-9}$) and circular polarization ($h^2|\Omega_V|\simeq4\times10^{-7}$).
It is the only 100\,m-scale pair whose polarization sensitivity falls below the one-e-fold BBN benchmark for a fully chiral background with $\Delta N_{\rm eff}=0.1$.
At km scales, AION-km--MAGIS-km reaches the lowest intensity threshold, $h^2\Omega_I\simeq1.6\times10^{-11}$.
ZAIGA paired with either MAGIS-km or AION-km gives the best polarization sensitivity, $h^2|\Omega_V|\simeq7\times10^{-9}$, nearly two orders of magnitude below the same benchmark.

\end{abstract}

%\keywords{gravitational waves / experiments, gravitational waves / theory,           primordial gravitational waves (theory)}

\newpage
\tableofcontents
\medskip

%=====================================================================Atom interferometers (AIs) are a promising technology for gravitational-wave detection in the sub-Hz to Hz band. 
\section{Introduction}

\begin{figure}[htbp]
\centering
\includegraphics[width=0.9\textwidth]{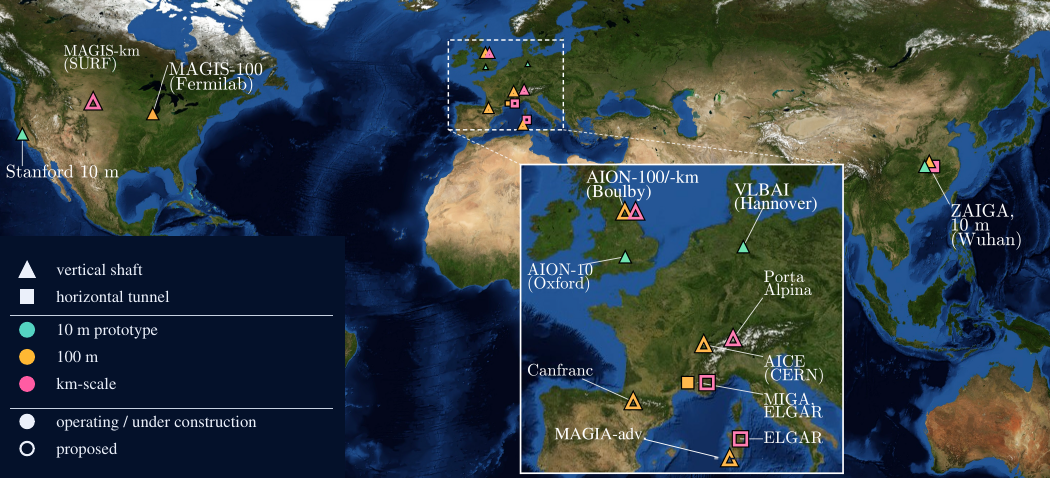}
\caption{Large-scale atom-interferometer experiments and candidate sites. Marker shape gives the baseline orientation (triangle: vertical shaft; square: horizontal tunnel), color indicates the scale ($\sim$10~m prototype, $\sim$100~m, km-scale), and marker fill indicates the status (filled: operating or under construction; open: proposed or candidate site). Located in the United States: the 10~m tower at Stanford~\cite{Dickerson:2013vlp,Asenbaum:2020era}, MAGIS-100 at Fermilab~\cite{MAGIS-100:2021etm} and the MAGIS-km candidate site SURF~\cite{MAGIS-100:2021etm,Heise:2026surf}. Located in Europe (inset): AION-10 at Oxford~\cite{Bongs:2025aion10} and Boulby, a candidate site for AION-100 and AION-km~\cite{Badurina:2019hst,TVLBAI:2025ws2}; VLBAI at Hannover~\cite{Hartwig:2015zza}; AICE in the PX46 shaft at CERN~\cite{AICE:2025loi,Arduini:2026vxb}; MIGA (horizontal, 150~m) at LSBB~\cite{Canuel:2017rrp}; the ELGAR candidate sites LSBB and Sos Enattos~\cite{Canuel:2019abg}; MAGIA-advanced in a Sardinian mine shaft~\cite{Tino:2020nla} (the Sardinian marker is approximate); and the candidate sites Canfranc and Porta Alpina~\cite{TVLBAI:2025ws2,TVLBAI:2025espp}. Located in China: ZAIGA near Wuhan, a horizontal triangle with 1~km arms plus a vertical shaft~\cite{Zhan:2019quq}, next to the Wuhan 10~m interferometer~\cite{Zhou:2011grg,Zhou:2015pna}. Not shown: the space mission AEDGE~\cite{AEDGE:2019nxb}. Earth imagery: NASA Blue Marble.}
\label{fig:map}
\end{figure}

Atom interferometry is emerging as a powerful route to new fundamental physics. Ultracold atomic clouds act as exceptionally quiet, freely falling test masses, while their internal states provide a precise clock for the laser pulses that interrogate them. This combination makes atom interferometers (AIs) versatile probes of gravity, dark matter and gravitational waves (GWs). Several instruments are operating or under construction: the 10-m Stanford interferometer~\cite{Dickerson:2013vlp,Asenbaum:2020era}, AION-10 at Oxford~\cite{Bongs:2025aion10}, MAGIS-100 at Fermilab~\cite{MAGIS-100:2021etm}, MIGA at LSBB~\cite{Canuel:2017rrp}, VLBAI at Hannover~\cite{Hartwig:2015zza}, and ZAIGA near Wuhan~\cite{Zhan:2019quq,Zhou:2011grg,Zhou:2015pna}. Many further projects and candidate sites, spanning 100-m to kilometer scales, are proposed across North America, Europe and Asia \cite{MAGIS-100:2021etm,Heise:2026surf,Badurina:2019hst,Abend:2023jxv,TVLBAI:2025ws2,AICE:2025loi,Arduini:2026vxb,Canuel:2019abg,Tino:2020nla} (see \cref{fig:map}). Space-based efforts complement this terrestrial program. NASA’s Cold Atom Laboratory has demonstrated matter-wave interferometry aboard the International Space Station~\cite{Williams:2024gip}, while the proposed AEDGE mission would use long-baseline atom interferometry to explore fundamental physics~\cite{AEDGE:2019nxb}. Here, we focus on terrestrial atom interferometers and investigate their potential as a network for probing cosmology through the stochastic gravitational-wave background (SGWB), with particular emphasis on its chirality.

The SGWB is a powerful probe of fundamental physics in the early Universe~\cite{Caprini:2018mtu,Maggiore:2018sht,LISACosmologyWorkingGroup:2022jok,Maleknejad:2025clz}. Because gravitational waves couple universally to energy and momentum and propagate freely after production, a primordial background preserves information about the processes that generated it, allowing access to physics at energies inaccessible to colliders. The redshifted Hubble frequency $f_H(T)$ relates a horizon-scale wavelength at production to its frequency today.~\footnote{A GW with wavelength equal to the Hubble radius at temperature $T$ is observed today at
$f_H(T)\simeq1.6\times10^{-7}\,{\rm Hz}\,(g_*/100)^{1/6}(T/{\rm GeV})$
\cite{Caprini:2018mtu,Maggiore:2018sht,Maleknejad:2025clz}.}
 The nHz band of pulsar timing arrays (PTAs) corresponds to the horizon at the QCD scale, the mHz band of LISA to the TeV scale, and the mid-band of $0.01$--$10$\,Hz targeted by atom interferometers to $T\sim10^{5}$--$10^{8}$\,GeV. At the opposite end of the spectrum, searches above $10$~kHz target
backgrounds with no known astrophysical counterpart \cite{Aggarwal:2025noe},
for instance through graviton--photon conversion in magnetized cavities
read out with qumodes, as proposed in QuGrav~\cite{Kharzeev:2025lyu}. Subhorizon processes such as phase transitions can source GWs on scales smaller than the Hubble radius, so their peak frequency exceeds $f_H(T)$; consequently, a given observed frequency can correspond to a lower transition temperature. Astrophysical compact binaries also generate a stochastic foreground that can obscure an isotropic cosmological SGWB signal~\cite{LISACosmologyWorkingGroup:2022jok,Bartolo:2019yeu}.

The isotropic Stokes-$V$ component provides a distinctive probe of fundamental physics in the early Universe. Its ensemble mean vanishes if the source population is parity symmetric and propagation preserves parity. Finite astrophysical populations can leave a residual, and parity-violating propagation can generate a helicity asymmetry. Interpreting a measured monopole therefore requires a foreground and propagation model~\cite{Seto:2007tn,Crowder:2012ik,DallArmi:2023}. In some dynamical dark-energy models, the two GW helicities undergo different amplitude modulations during propagation~\cite{Perdiguero:2026Birefringence}. In Gaugessence, a non-Abelian model of dark
energy~\cite{Mehrabi:2015Gaugessence}, mixing between GWs
and tensor perturbations of the gauge field can induce
opposite phase shifts in the two GW
helicities~\cite{Caldwell:2018Opacity}. Chiral backgrounds can be produced in a broad range of well-motivated scenarios. During inflation, parity violation may arise from Abelian~\cite{Sorbo:2011rz,Cook:2011hg,Anber:2012du} or non-Abelian~\cite{Maleknejad:2011jw,Adshead:2013qp,Dimastrogiovanni:2012ew,Maleknejad:2016qjz} gauge fields, typically coupled through a Chern--Simons term to the inflaton or a spectator axion, or from a Chern--Simons coupling to gravity itself~\cite{Lue:1998mq,Alexander:2004us,Satoh:2007gn}. After inflation, chirality may be generated by the chiral magnetic effect~\cite{Kharzeev:2007jp,Fukushima:2008xe,Kharzeev:2013ffa}, which can trigger a chiral plasma instability even in the standard cosmological model~\cite{Brandenburg:2023imm}; by helical turbulence~\cite{Kahniashvili:2005qi} in the primordial plasma stirred by first-order phase transitions, such as electroweak or QCD transitions beyond the Standard Model~\cite{Witten:1984rs,Kamionkowski:1993fg}; by primordial magnetic fields coupled to the cosmic plasma~\cite{Brandenburg:2021aln}; by gauge preheating~\cite{Adshead:2018preheatingGW}; and by audible axions~\cite{Machado:2018nqk}. Parity-violating GW production in axion inflation is reviewed in Refs.~\cite{Maleknejad:2012fw,Maleknejad:2025clz}, while broader reviews of early-Universe GW sources are given in Refs.~\cite{LISACosmologyWorkingGroup:2022jok,Maleknejad:2025clz}.
 Several of these sources peak naturally in the mid-band, which makes its chirality a target worth pursuing.

Measuring isotropic $V$ is a geometric challenge: a single planar interferometer is blind to it~\cite{Seto:2006hf,Seto:2007tn,Smith:2016jqs}. A chiral response can be obtained by cross-correlating widely separated detectors with non-parallel planes, as in LIGO--Virgo--KAGRA \cite{Seto:2007tn,Crowder:2012ik,Martinovic:2021hzy}  and LISA--Taiji \cite{Orlando:2020oko,Seto:2020zxw}, or through the motion-induced dipole anisotropy~\cite{Domcke:2019zls}. A recent proposal shows that a co-located design can also probe $V$ if made slightly chiral: adding a slightly tilted, non-coplanar arm to the design, with $\theta\simeq1.7^\circ$, forms the squashed-pyramid geometry of SPIN~\cite{Kharzeev:2026imw}. At lower frequencies, the CMB probes chirality through $TB/EB$ correlations~\cite{Lue:1998mq,Saito:2007kt,Gluscevic:2010vv,Thorne:2017jft}; PTAs access $V$ only through anisotropy~\cite{Kato:2015bye,Belgacem:2020nda}.

The structure of this paper is as follows.
Section~\ref{sec:sites} introduces the instruments and their phase response. Section~\ref{sec:xcorr} derives the pair overlaps and noise model. Section~\ref{sec:sens} compares the resulting intensity and circular-polarization sensitivities, and Sec.~\ref{sec:conclusions} concludes. Appendix~\ref{app:networks} gives the effective overlaps of the ELGAR and ZAIGA arrays, and Appendix~\ref{app:noise} the details of the noise budget.

%=======================================================================
\section{Atom interferometers and their gravitational-wave response}\label{sec:sites}
%=======================================================================

A pair of atom interferometers can probe gravitational waves
by comparing the phases measured at opposite ends of a
baseline~\cite{Dimopoulos:2008sv,Graham:2012sy}. The two interferometers
form a gradiometer and share a laser system that supplies the pulses
to split, redirect, and recombine their atomic wave packets. We first
describe the baseline geometries available to terrestrial detector
networks and then derive the gravitational-wave response of a single
gradiometer.

\subsection{Terrestrial atom-interferometer networks}

\begin{figure}[htbp]
    \centering    \includegraphics[width=\linewidth]{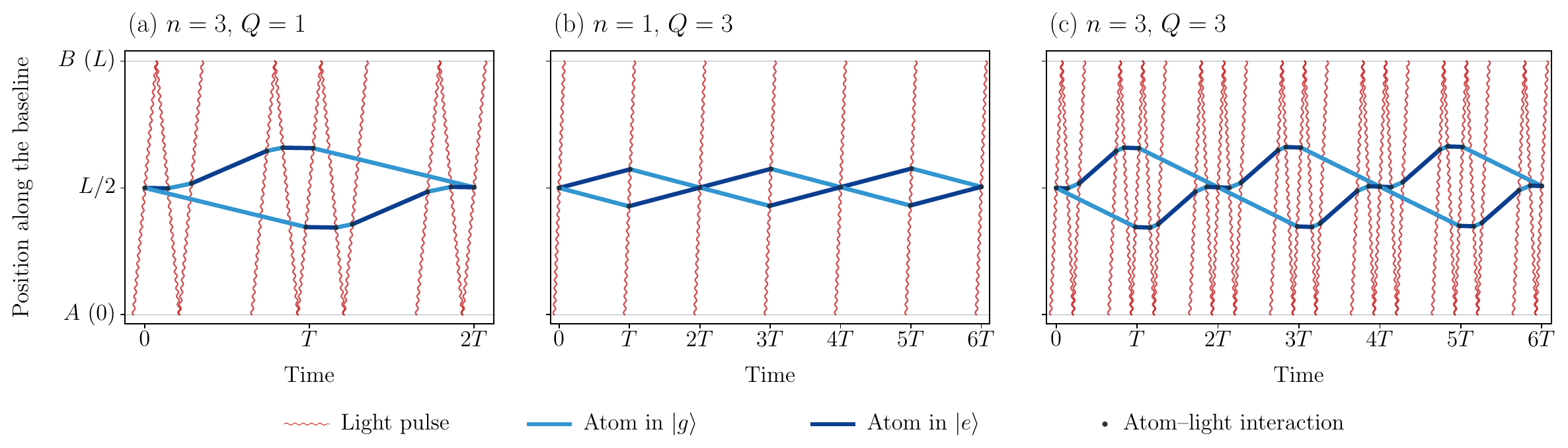}
    \caption{Spacetime diagrams of three light-pulse atom-interferometer
    sequences with (a) $(n,Q)=(3,1)$, (b) $(n,Q)=(1,3)$, and
    (c) $(n,Q)=(3,3)$, where $n$ is the momentum-transfer order and $Q$
    is the number of interferometer loops. Time runs horizontally, and
    the vertical axis is the laser-link coordinate. The diagram separates the internal paths schematically and suppresses common ballistic motion. The external laser stations bound the link.
    Red wavy lines represent laser pulses. Light and dark blue segments
    trace the atomic trajectories in the ground state $|g\rangle$ and
    excited state $|e\rangle$, respectively. Dots mark atom--light
    interactions within the effective splitting, mirror and recombination operations.}
    \label{fig:atom-light-sequences}
\end{figure}

Proposed terrestrial detectors fall into two broad geometric classes.
Vertical designs place interferometers at different heights along a
shaft, while horizontal designs position them along tunnel arms.  For each detector, we denote by $L$ the length of the instrument
along the interrogation axis, by $T$ the pulse-timing parameter, and by $\dphi$
the phase-noise amplitude spectral density (ASD) of the differential gradiometer
readout. The gradiometer readout is the difference of the phases of two endpoint interferometers. If each endpoint readout has the shot-noise ASD $\dphiend$ and the two endpoint noises are independent, the effective phase-noise ASD of the differential readout is
\begin{equation}
  \dphi=\sqrt{2}\,\dphiend.
  \label{eq:dphi}
\end{equation}
Here and below, $\dphi$ always denotes the effective (differential-channel) ASD, and all values of $\dphi$ reported in this paper, including those in Table~\ref{tab:detector-benchmarks}, are effective values. Throughout, $\keff=nk$, where $k=2\pi/\lambda$ is the single-photon wave number and $n\hbar k$ is the momentum splitting within one interferometer. 
{
We denote by $Q$ the number of successive loops traced by the two
arms in spacetime during a single interferometer sequence, as
illustrated in \cref{fig:atom-light-sequences}. Each loop lasts $2\tau$,
so the wave packets recombine at the final beam splitter at $t=2Q\tau$.
The single-loop sequence ($Q=1$) gives the broadband response.
For $Q>1$, additional mirror pulses redirect the wave packets so that
the gravitational-wave phase shifts from successive loops add
coherently at the fundamental resonance $f_{\rm res}=1/(2\tau)$.
At fixed $n$ and $\tau$, this enhances the on-resonance phase response
by a factor of $Q$ relative to a single loop, with a bandwidth
$\Delta f\sim f_{\rm res}/Q$~\cite{Graham:2016plp}.}

{{
In the instantaneous-pulse approximation, the $Q$-loop resonant
sequence has effective pulse operations at $t=j\tau$, with
$j=0,\ldots,2Q$~\cite{Graham:2016plp}. The arms meet at even
multiples of $\tau$ and reach their maximum separation $n v_{\rm rec} \tau$ at
odd multiples, where $v_{\rm rec}=\hbar k/m$ is the single-photon recoil
velocity, $k$ the laser wavenumber, and $m$ the atomic mass. The
midpoint of the two arms follows a ballistic trajectory with launch
velocity $\bar v_0$. For the symmetric launch $\bar v_0=gQ\tau$, which
minimizes the height required, the lowest and highest points reached
by either arm, measured from the launch point, are
\[
z_{\min}=\min\!\left\{0,\,
  \left(Q-\tfrac12\right)g\tau^2-\tfrac12 n v_{\rm rec}\tau\right\},
\qquad
z_{\max}\leq\tfrac12 g(Q\tau)^2+\tfrac12 n v_{\rm rec}\tau .
\]
The lower arm is lowest at the first and last odd multiples of $\tau$
and dips below the launch point only if $n v_{\rm rec}>(2Q-1)g\tau$. Two
identical trajectories offset vertically by $D$ fit in a shaft of
length $L\geq D+z_{\max}-z_{\min}$, so a sufficient condition is
\[
L\geq D+\tfrac12 g(Q\tau)^2+\tfrac12 n v_{\rm rec}\tau
+\max\!\left\{0,\,
  \tfrac12 n v_{\rm rec}\tau-\left(Q-\tfrac12\right)g\tau^2\right\},
\]
where the last term is $-z_{\min}$. For odd $Q$, this condition is
also necessary, because the midpoint reaches its apex when the arms
are maximally separated. For even $Q$, it overestimates the required
height by at most $\tfrac12 g\tau^2$. %The simpler conditions $L\geq D+n v_{\rm rec}T$ and $L\geq D+\tfrac12 g(QT)^2$ are each necessary for every $Q$, but neither is sufficient on its own.
}}

\begin{figure}[htbp]
\centering
\includegraphics[width=\textwidth]{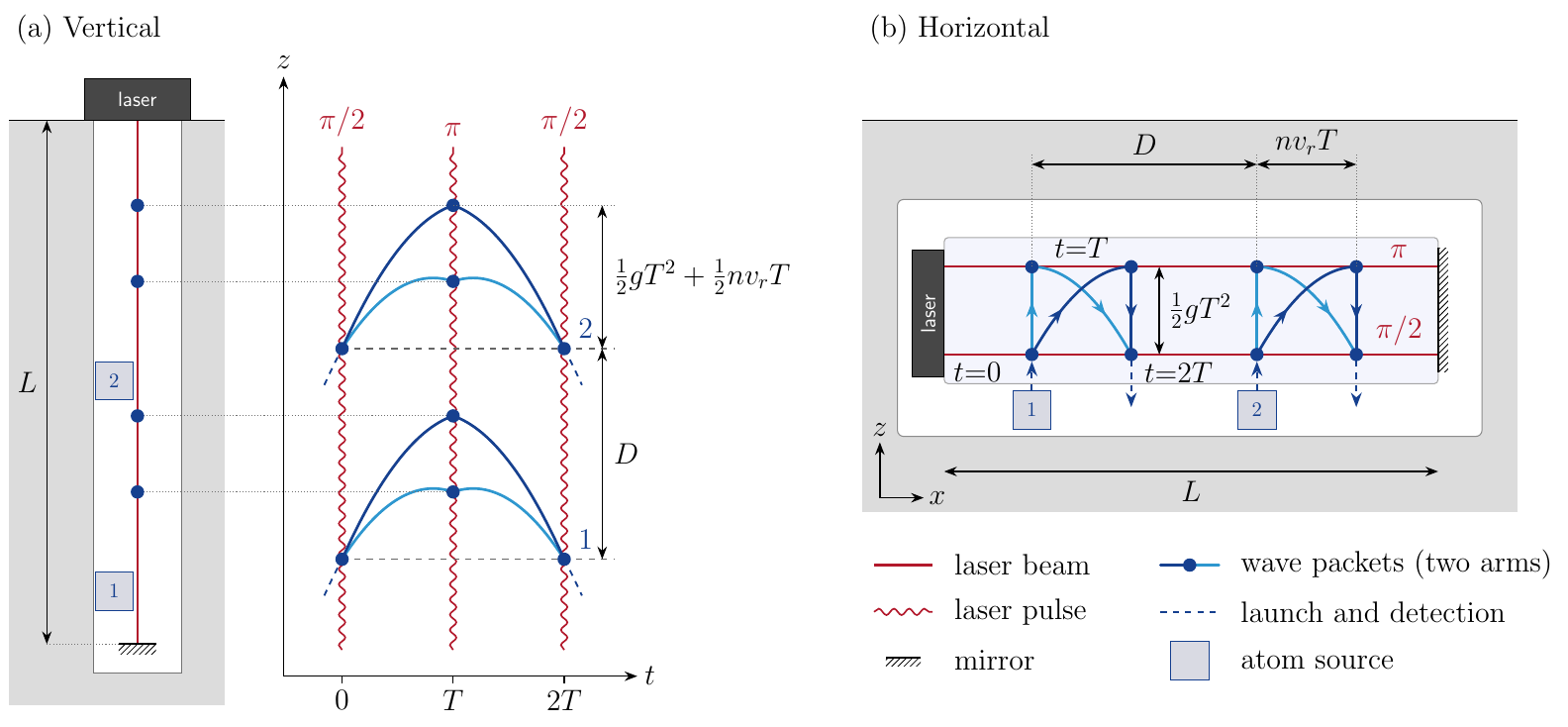}
\caption{Schematic geometry of terrestrial atom-interferometer gradiometers
(not to scale). Two atomic ensembles, labeled 1 and 2 and separated by
$D$, are interrogated by a common laser in a single-loop ($Q=1$)
sequence of $\pi/2$, $\pi$, and $\pi/2$ pulses at $t=0$, $\tau$, and $2\tau$,
respectively. The dark blue arm receives the momentum kick $n\hbar k$
at the first pulse and the light blue arm receives it at the mirror
pulse. Dashed blue lines indicate launch and detection.
\textbf{(a)} Vertical configuration with $n=1$.
The shaft schematic on the left shows the vertical laser beam in a
vacuum tube of length $L$. The blue dots mark the wave-packet positions
at the mirror pulse. In the space-time diagram on the right, the two
arms of each interferometer recombine at their launch height at $2\tau$.
At $\tau$, the lower packets of ensembles 1 and 2 are separated by $D$.
The upper packet of ensemble 2 lies $\tfrac12 g\tau^2+\tfrac12 v_{\rm rec}\tau$
above its launch height, where $\tfrac12 g\tau^2$ is the rise of the
midpoint between the arms and $v_{\rm rec}\tau$ is the full arm separation,
with $v_{\rm rec}=\hbar k/m$.
\textbf{(b)} Horizontal configuration. The trajectories are shown in
the $(x,z)$ plane of a tunnel of available length $L_{\rm tun}$ (labeled $L$ in the drawing). The atoms are launched
vertically through two horizontal beams. The lower beam drives the
two $\pi/2$ pulses, and the upper beam drives the $\pi$ pulse at the
fountain apex, a height $\tfrac12 g\tau^2$ above the lower beam. At $\tau$,
the arms are separated horizontally by $n v_{\rm rec}\tau$. The two arcs cross
only in projection because the packets pass the crossing point at
different times. For the vertical launch drawn, the net horizontal displacement after one loop is $x(2\tau)-x(0)=n v_{\rm rec} \tau$.}
\label{fig:detector-geometry}
\end{figure}

{
For horizontal detectors, the momentum kicks separate the wave packets
along the tunnel, while the atoms rise and fall together under gravity.
Consider the vertical launch shown in \cref{fig:detector-geometry}(b).
The atoms initially have zero horizontal velocity, and the first beam
splitter gives one arm a horizontal velocity $n v_{\rm rec}$. The subsequent
mirror operations exchange the horizontal velocities of the two arms,
so their midpoint moves uniformly at $n v_{\rm rec}/2$. Within each loop the
maximum arm separation is $n v_{\rm rec} \tau$. At the end of the $j$th loop,
the arms meet at $x(2j\tau)=x(0)+j n v_{\rm rec} \tau$. The full horizontal extent
of one interferometer over $Q$ loops is therefore $Qn v_{\rm rec} \tau$. The vertical motion is common to both arms. For a symmetric fountain
of duration $2Q\tau$, the vertical launch velocity is $gQ\tau$, and the
atoms reach their apex at $t=Q\tau$, a height $\tfrac12 g(Q\tau)^2$ above
the launch point. Thus, for two ensembles separated horizontally by
$D$, the longitudinal and vertical clearance conditions are
\[
  L_{\rm tun} \geq D+Qn v_{\rm rec} \tau,
  \qquad
  z_{\rm clr} \geq \tfrac12 g(Q\tau)^2,
\]
where $L_{\rm tun}$ is the available tunnel length and $z_{\rm clr}$ is the available height above the launch point.
For $Q=1$, these reduce to the dimensions shown in
\cref{fig:detector-geometry}(b). For $Q>1$, the effective pulse
operations at $t=jT$ occur at heights
$z(j\tau)-z(0)=\tfrac12 g\tau^2 j(2Q-j)$, so the interrogation light must
also reach the atoms at the intermediate heights. The factor of $Q$ in the longitudinal condition arises from the
horizontal drift of the midpoint. If the horizontal launch velocity
is instead chosen so that the two arms move at $\pm n v_{\rm rec}/2$ after
the first beam splitter, the midpoint remains fixed along the tunnel.
All $Q$ loops then occupy the same horizontal interval, and the
longitudinal condition reduces to $L_{\rm tun}\geq D+n v_{\rm rec} \tau$.

The loop number $Q$ depends on the pulse sequence and the target
frequency. For the 100\,m-class vertical detectors, AICE adopts
$Q=1$ for broadband surveys and illustrates resonant operation with
$Q=3$, while MAGIS-100 considers both single-loop and multi-loop
sequences~\cite{Arduini:2026vxb,MAGIS-100:2021etm}. The AION-100
and AION-km gravitational-wave forecasts assume predominantly resonant
operation, with the accessible values of $Q$ limited by the pulse
budget and the atomic flight time~\cite{Badurina:2019hst}. For example,
a separate optimization finds $Q=9$ at $2.58\,\mathrm{Hz}$ for a
100\,m shaft and $Q=5$ at $0.91\,\mathrm{Hz}$ for a 2\,km
shaft~\cite{Schach:2025jmp}. Among the horizontal designs, the 1\,km
ZAIGA-GW proposal uses a single-loop Raman sequence
($Q=1$)~\cite{Zhan:2019quq}. ELGAR instead uses a four-pulse Bragg
double loop with pulses at $0,\tau,3\tau,4\tau$, whose distinct timing requires
its own transfer function~\cite{Canuel:2019abg}.}

\Cref{fig:detector-geometry} shows how the laser pulses split,
redirect, and recombine the atomic wave packets in vertical (left)
and horizontal (right) atom interferometers. The timing of these
pulses shapes the gradiometer's frequency response. Among the
detectors considered here, AION, AICE, and MAGIS use the illustrated
three-pulse sequence for broadband operation on single-photon clock
transitions~\cite{MAGIS-100:2021etm,Badurina:2019hst,Arduini:2026vxb}.
ZAIGA uses the same sequence with Raman transitions~\cite{Zhan:2019quq},
and ELGAR uses a four-pulse Bragg sequence~\cite{Canuel:2019abg}.
\Cref{tab:detector-benchmarks} summarizes the detector configurations
and benchmark parameters adopted in this work. The notation used throughout this section is summarized in \cref{tab:gradiometer-notation}.

\begin{table}[htbp]
\centering
\small
\setlength{\tabcolsep}{8pt}
\renewcommand{\arraystretch}{1.15}
\begin{tabular}{@{}llllcccc@{}}
\toprule
Detector & Atom & Geometry & Site
         & $L$ (m) & $n$ & $T$ (s)
         & $\delta\phi$ ($\mathrm{rad}/\sqrt{\mathrm{Hz}}$) \\
\midrule
\textit{AION-100}~\cite{Badurina:2019hst}
 & Sr & Vertical & Boulby
 & $100$ & $4\times10^4$ & $1.4$ & $10^{-5}$ \\
\textit{AICE}~\cite{Arduini:2026vxb}
 & Sr & Vertical & CERN, PX46
 & $140$ & $4\times10^4$ & $2.5$ & $10^{-5}$ \\
\textit{AION-km}~\cite{Badurina:2019hst}
 & Sr & Vertical & Boulby
 & $2\times10^3$ & $4\times10^4$ & $5$ & $3\times10^{-6}$ \\
\midrule
MAGIS-100~\cite{MAGIS-100:2021etm}
 & Sr & Vertical & Fermilab
 & $100$ & $4\times10^4$ & $1.4$ & $\sqrt{2}\times10^{-5}$ \\
\textit{MAGIS-km}~\cite{MAGIS-100:2021etm}
 & Sr & Vertical & SURF, Lead
 & $2\times10^3$ & $4\times10^4$ & $5$ & $3\times10^{-6}$ \\
\midrule
\textit{ELGAR}~\cite{Canuel:2019abg}
 & Rb & Horizontal & LSBB, Rustrel
 & $1.63\times10^4$ & $10^3$ & $0.2$ & $\sqrt{2}\times10^{-6}$ \\
\textit{ZAIGA}~\cite{Zhan:2019quq}
 & Rb & Horizontal & Near Wuhan
 & $10^3$ & $2\times10^3$ & $1$ & $10^{-7}$ \\
\bottomrule
\end{tabular}
\caption{Detector inputs. For vertical instruments, $L$ is the model shaft length. The nominal AI separation $D_0$ is 50\,m for the two 100\,m towers, 109\,m for AICE and 2\,km for the two km-scale detectors. Case~1 uses $D=L/2$. For ELGAR and ZAIGA, the length shown is the separation of the endpoints of one gradiometer. Phase ASDs are one-sided and differential per gradiometer. The ELGAR arm difference has ASD $2\times10^{-6}/\sqrt{80}$. The common $3\times10^{-6}$ km target is a comparison assumption. Section~\ref{sec:vertical-km} also treats the MAGIS endpoint-noise alternative. Italics denote proposed configurations.}
\label{tab:detector-benchmarks}
\end{table}

\begin{table}[htbp]
\centering
\small
\renewcommand{\arraystretch}{1.2}
\setlength{\tabcolsep}{4pt}
\begin{tabularx}{\textwidth}{@{}l>{\raggedright\arraybackslash}X
  @{\hspace{2em}}l>{\raggedright\arraybackslash}X@{}}
\toprule
Symbol & Physical meaning & Symbol & Physical meaning \\
\cmidrule(r{1em}){1-2}\cmidrule(l{1em}){3-4}
$L_a$ & Vertical shaft length (horizontal lengths as in Table~\ref{tab:detector-benchmarks})
 & $T_a$ & Nominal interrogation time \\
$D_a$ & AI separation, $\Delta z_a$ for a vertical gradiometer
 & $\tau_a$ & Interrogation time per diamond (loop) \\
$H_a$ & Available height for each atomic fountain
 & $Q_a$ & Number of diamonds (loops), also written $Q$ \\
$\delta\ell_a$ & Maximum wave-packet separation within one AI
 & $\mathcal{T}_a(f)$ & GW phase transfer function \\
$v_{\rm rec}$ & Single-photon recoil velocity
 & $r_a(f)$ & Strain-referred noise ASD \\
$n_a$ & Large momentum transfer (LMT) order
 & $\delta\phi_a$ & Differential phase-noise ASD \\
\bottomrule
\end{tabularx}
\caption{Summary of the notation used for detector $a$.
The left columns list the geometric and recoil parameters,
while the right columns summarize the pulse-sequence parameters,
GW response and noise quantities.}
\label{tab:gradiometer-notation}
\end{table}

\subsection{Gravitational-wave response of atom interferometers}

A passing gravitational wave perturbs the light-travel time along the
baseline, producing a differential phase between the two atom
interferometers. To describe the response to a stochastic background,
we decompose the gravitational-wave field into plane waves of definite
helicity. For a wave arriving from the sky direction $\hat{\bm e}_r(\theta,\phi)$,
the propagation direction is $\kh=-\hat{\bm e}_r$. We choose the
transverse basis $(\hat{\bm e}_\theta,-\hat{\bm e}_\phi)$ so that
$(\hat{\bm e}_\theta,-\hat{\bm e}_\phi,\kh)$ is right-handed. The
transverse-traceless metric perturbation then takes the form
\be
  h_{ij}(t,\bm x)
  = \sum_{A=R,L}
    \int_{-\infty}^{\infty}\!df
    \int\!d\Omega_{\kh}\,
    h_A(f,\kh)\,e^A_{ij}(\kh)\,
    e^{-2\pi i f(t-\kh\cdot\bm x/c)} .
  \label{eq:fourier}
\ee
With this two-sided Fourier integral, reality requires $h_R(-f,\kh)=h_L(f,\kh)^*$ and $h_L(-f,\kh)=h_R(f,\kh)^*$. The circular polarization tensors satisfy
$e^A_{ij}e^{B*}_{ij}=2\delta_{AB}$.\footnote{In our transverse basis $(\hat e_\theta,\,-\hat e_\phi,\,\hat k)$ with
$\hat k=-\hat r$, the linear polarization tensors are
$e^+_{ij}=(\hat e_\theta)_i(\hat e_\theta)_j
         -(\hat e_\phi)_i(\hat e_\phi)_j$
and
$e^\times_{ij}=-[(\hat e_\theta)_i(\hat e_\phi)_j
                +(\hat e_\phi)_i(\hat e_\theta)_j]$.
We define $e^{R,L}_{ij}=(e^+_{ij}\pm i e^\times_{ij})/\sqrt{2}$.
The sign of $e^\times_{ij}$ compensates for $\hat k=-\hat r$: written in terms
of the propagation direction $\hat k$, our basis is the right-handed triad
$(\hat e_\theta(\hat k),\,\hat e_\phi(\hat k),\,\hat k)$ of
Ref.~\cite{Seto:2007tn}, and our $e^{R,L}_{ij}$ coincide with theirs.} We model the background as a zero-mean Gaussian field that is
stationary, statistically homogeneous, and isotropic. For $f,f'>0$,
we define the one-sided, sky-integrated helicity spectra
$\mathcal S_{AA}(f)$ by \cite{Romano:2016dpx}
\be
  \big\langle h_A(f,\kh)\,h_B^*(f',\kh') \big\rangle
  = \frac{\delta_{AB}}{8\pi}\,\mathcal S_{AA}(f)\,
    \delta(f-f')\,\delta^2(\kh,\kh') ,
  \label{eq:corr}
\ee
with no sum over $A$. The angular delta function is normalized by
$\int d\Omega_{\kh'}\,\delta^2(\kh,\kh')=1$.

The Stokes spectra $I$ and $V$ describe the total strain power and
its net circular polarization, respectively. Our sign convention is
\be
  I(f)=\mathcal S_{RR}(f)+\mathcal S_{LL}(f), \qquad
  V(f)=\mathcal S_{RR}(f)-\mathcal S_{LL}(f).
  \label{eq:stokes}
\ee
Thus $V>0$ denotes an excess of right-handed power. The circular
polarization fraction $\Pi(f)=V(f)/I(f)$ satisfies $|\Pi(f)|\leq 1$
wherever $I(f)>0$. Writing $\varepsilon_{\rm GW}$ for the gravitational-wave energy
density and $\rho_c=3H_0^2/(8\pi G)$ for the present critical mass
density, we obtain
\be
  \Omega_{\rm GW}(f)
  \equiv \frac{1}{\rho_c c^2}
         \frac{d\varepsilon_{\rm GW}}{d\ln f}
  = \frac{2\pi^2}{3H_0^2}\,f^3 I(f).
  \label{eq:omega}
\ee
Additionally, we define the dimensionless Stokes spectra by
\be
  \Omega_X(f)\equiv\frac{2\pi^2}{3H_0^2}\,f^3 X(f),
  \qquad X=I,V.
\ee

%---------------------
A stochastic gravitational-wave background produces correlated phase
fluctuations across a network of gradiometers. We write the differential
phase measured by gradiometer $a$ as
\be
  \Delta\phi_a(t)=s_a(t)+\eta_a(t),
\ee
where $s_a$ is the gravitational-wave signal and $\eta_a$ is the
instrumental noise, assumed to be statistically independent of the
background. We use the frequency argument $f$ to denote Fourier
amplitudes. For stationary noise, we define the one-sided phase-noise
cross-spectral density matrix $N_{ab}(f)$ at $f,f'>0$ by
\be
  \big\langle \eta_a(f)\,\eta_b^*(f') \big\rangle
  = \frac{1}{2}\,\delta(f-f')\,N_{ab}(f).
  \label{eq:noise-corr}
\ee
Its diagonal elements are the total phase-noise power spectral densities
of the individual gradiometers; in the shot-noise limit
\be
  N_{aa}(f)=\dphi_a(f)^2,
  \label{eq:noise-diag}
\ee
where $\dphi_a(f)$ is the effective phase-noise  ASD
defined in \cref{eq:dphi}. The off-diagonal elements describe noise
correlations between different gradiometers. In the limit of independent
atom shot noise, the matrix reduces to
\be
  N_{ab}(f)=\delta_{ab}\,\dphi_a(f)^2.
  \label{eq:noise-uncorr}
\ee

The gravitational-wave signal depends on the strain projected along
the baseline of each gradiometer. For a baseline with unit vector
$\uh_a$, the projected strain is $u_a^i u_a^j h_{ij}$, giving the
antenna pattern $F_a^A(\kh)=u_a^i u_a^j e^A_{ij}(\kh)$ for
polarization $A$. With the propagation direction
$\kh=-\hat{\bm e}_r$ and the transverse basis defined above, the
linear polarization patterns are
\begin{align}
  F_a^+(\kh)
  &= (\uh_a\cdot\hat{\bm e}_\theta)^2
   - (\uh_a\cdot\hat{\bm e}_\phi)^2, \\
  F_a^\times(\kh)
  &= -2(\uh_a\cdot\hat{\bm e}_\theta)
       (\uh_a\cdot\hat{\bm e}_\phi).
\end{align}
The circular polarization patterns are therefore
$F_a^{R,L}=(F_a^+\pm iF_a^\times)/\sqrt{2}$, with the upper sign
for $R$. In the long-wavelength limit, the response factorizes into the
angular pattern $F_a^A(\kh)$ and a frequency-dependent phase transfer
function $\mathcal T_a(f)$. For the benchmark sequences of \cref{tab:detector-benchmarks} the transfer magnitudes are~\cite{Zhan:2019quq,Badurina:2019hst,Canuel:2019abg,Graham:2016plp}
\be
  |\mathcal{T}_a(f)|=2\,n_a k_a D_a
  \begin{cases}
    \sin^2(\pi fT_a),
      & \text{ZAIGA},\\[4pt]
    2|\sin(2\pi fT_a)|\sin^2(\pi fT_a),
      & \text{ELGAR},\\[4pt]
    \bigl|\sin(\pi fT_a)\,
      \sin\!\bigl(\pi f[T_a-(n_a-1)t_{\ell,a}]\bigr)\,
      \sinc(\pi f n_a t_{\ell,a})\bigr|,
      & \text{AION, AICE, MAGIS}.
  \end{cases}
  \label{eq:Q-lw}
\ee
This transfer function assumes instantaneous light pulses, an approximation valid when the GW-induced modulation varies negligibly over a pulse of duration $t_p$, i.e., when $2\pi f t_p \ll 1$. Here $D_a$ is the separation of the sampled ensembles and $t_{\ell,a}$ is the one-way optical transit time in the adopted single-link approximation. The shaft length $L_a$ separately bounds the fountain trajectories. We use $\sinc x=\sin x/x$. Figures use the zero-transit limit to compare fixed sequences. Table~\ref{tab:km-sens} also gives case~1 with $t_{\ell,a}=D_a/c$ for the vertical links. This choice identifies the optical link length with the ensemble spacing. Emitters at the ends of the shaft would instead have a station separation of $L_a$. In the finite-delay noise diagnostic we use the same tidal acceleration-to-phase filter for the GW and seismic gradients; a distributed optical system would require its own transfer functions.

The gravitational-wave contribution to the differential phase at
gradiometer position $\bm x_a$ is then
\be
  s_a(f)
  = \mathcal{T}_a(f)\sum_{A=R,L}\int d\Omega_{\kh}\,
    F_a^A(\kh)\,h_A(f,\kh)\,
    e^{2\pi i f\kh\cdot\bm x_a/c}.
  \label{eq:ai-phase}
\ee

\paragraph{Single-detector sensitivity from the auto-spectrum.}
For a single gradiometer, the measured differential phase is the sum of
statistically independent signal and noise contributions. For $f,f'>0$,
its auto-correlation is
\be
  \big\langle \Delta\phi_a(f)\,\Delta\phi_a^*(f') \big\rangle
  = \frac{1}{2}\,\delta(f-f')
    \left[
      \frac{4}{15}\,|\mathcal{T}_a(f)|^2 I(f) + N_{aa}(f)
    \right] ,
  \label{eq:phase-auto}
\ee
where $I(f)$ is the sky-integrated intensity and $N_{aa}(f)$ is the
one-sided power spectral density of the phase noise. The two helicities
enter the auto-spectrum of a single baseline with equal weight, so it
carries no information on $V(f)$. The intensity can be inferred only as
an excess of phase power over a model of the instrumental noise. Consider a band $[f_1,f_2]$ of width $\Delta f=f_2-f_1$, centered on $f$,
over which the signal and noise spectra vary slowly. An observation of
duration $\tobs$ provides approximately $\tobs\,\Delta f$ independent
frequency bins, in each of which the measured power fluctuates by order
unity about its mean. In the weak-signal limit, averaging over these bins
determines the auto-spectrum with a fractional statistical uncertainty
$(\tobs\,\Delta f)^{-1/2}$. If the noise spectrum is known exactly, the
expected signal-to-noise ratio is therefore
\be
  {\rm SNR}_{\rm auto}(f)
  \simeq \sqrt{\tobs\,\Delta f}\,
  \frac{4\,|\mathcal{T}_a(f)|^2 I(f)}{15\,N_{aa}(f)}
  = \sqrt{\tobs\,\Delta f}\,
  \frac{\Omega_{\rm GW}(f)}{\Omega_{{\rm N},a}(f)} ,
  \label{eq:snr-auto}
\ee
where the second equality uses
$\Omega_{\rm GW}(f)=2\pi^2 f^3 I(f)/(3H_0^2)$, and $\Omega_{{\rm N},a}(f)
  \equiv \frac{5\pi^2}{2H_0^2}
  \frac{f^3 N_{aa}(f)}{|\mathcal{T}_a(f)|^2} $
is the noise-equivalent energy density of detector $a$.

In practice, the instrumental noise spectrum is estimated from a model,
$N^{\rm model}_{aa}(f)=N_{aa}(f)+\delta N_{aa}(f)$. Subtracting the
model from the measured auto-spectrum introduces a residual
$-\delta N_{aa}(f)$, equivalent in magnitude to a GW energy density
$\Omega_{{\rm N},a}(f)\,|\delta N_{aa}(f)|/N_{aa}(f)$. Underestimating
the noise can therefore mimic a stochastic signal, while overestimating
it can mask one. For a broad, slowly varying template, the statistical error in a band $\Delta f$ scales as $1/\sqrt{\tobs\Delta f}$. A necessary sensitivity estimate compares the target with both that error and the magnitude of the residual bias. Once the statistical error
falls below the fractional noise bias, further gains require a more
accurate noise model.

For a primordial component flat over logarithmic width $\Delta\ln f$ and negligible elsewhere, let $\Omega_{\rm ref}=5.6\times10^{-6}\Delta N_{\rm eff}/\Delta\ln f$ (Sec.~\ref{sec:sens}) and $h=H_0/(100\,{\rm km\,s^{-1}Mpc^{-1}})$. A necessary order-of-magnitude condition for a single-gradiometer search is
\be
h^2\Omega_{{\rm N},a}(f)\max\!\left[\frac{\rho_\star}{\sqrt{\tobs\Delta f}},\frac{|\delta N_{aa}|}{N_{aa}}\right]\lesssim \Omega_{\rm ref} ,
\label{eq:bbn-window}
\ee
where $\rho_\star$ is the signal-to-noise ratio required for a detection.
If the bias has an unknown sign and a known bound, a conservative detection threshold adds the bias bound to the required statistical excess.
If the background maintains a comparable amplitude over several
e-folds, the BBN bound imposes a tighter limit. For a cross-correlation
between two sites, the relevant bias is instead set by the residual
noise cross-spectrum.

Atom-gradiometer arrays offer a way to reduce the gravity-gradient
contribution to this uncertainty. In the horizontal configuration
proposed by Chaibi et al.~\cite{Chaibi:2016dze} and adopted for ELGAR, several gradiometers
sample a common long-wavelength GW signal while resolving spatial
variations in the local gravity field~\cite{Canuel:2019abg}.
For a single-site auto-correlation search, the residual uncertainty
in the phase-noise spectrum must still satisfy \cref{eq:bbn-window}. For a cross-correlation between sites,
local noise enters the statistical variance, while any environmental
bias is set by the residual noise cross-spectrum.

%=======================================================================
\section{Atom-interferometer pairs and stochastic gravitational waves}\label{sec:xcorr}
%=======================================================================

Cross-correlating two gradiometers offers two advantages in the search
for a stochastic gravitational-wave background. First, if the instrumental
noises at the two sites are uncorrelated, their contributions average to
zero in the cross-spectrum, allowing the common GW signal to be extracted
\cite{Michelson:1987,Christensen:1992wi,Flanagan:1993ix,Allen:1997ad}.
Second, the auto-spectrum of a single gradiometer is blind to isotropic
circular polarization because it weights the two GW helicities equally.
A suitably oriented pair of separated gradiometers can weight the two
helicities differently, making their power imbalance observable. We now
derive how the baseline orientations and the separation between the sites
determine the response to the intensity $I(f)$ and circular polarization
$V(f)$.
%---------------

\subsection{Vertical and horizontal baselines on the Earth}\label{sec:earth}

We denote the vector from site $b$ to site $a$ by
\be
  \Delta\bm x_{ab}=\bm x_a-\bm x_b .
\ee
For an ordered pair of gradiometers $(a,b)$, combining \cref{eq:ai-phase}
with Eqs.~\eqref{eq:corr} and~\eqref{eq:stokes} gives, for $f,f'>0$,
\be
  \big\langle s_a(f)\,s_b^{*}(f')\big\rangle
  =\frac12\,\delta(f-f')\,C_{ab}(f),
  \label{eq:signal-cross}
\ee
where the one-sided signal cross-spectrum is
\be
  C_{ab}(f)=\mathcal{T}_a(f)\,\mathcal{T}_b^{*}(f)\,
   \Big[\gamma_I^{ab}(f)\,I(f)+\gamma_V^{ab}(f)\,V(f)\Big],
  \label{eq:C}
\ee
and $\gamma_I^{ab}$ and $\gamma_V^{ab}$ are the overlap reduction
functions for intensity and circular polarization. For the forecast we assume independent noise at distinct sites and set $N_{ab}=0$ for distinct-site readouts
(see \cref{eq:noise-uncorr}). In this case, \cref{eq:signal-cross} is also the
cross-correlation of the measured phases $\Delta\phi_a$ and $\Delta\phi_b$
of two distinct gradiometers.

Let $\uh_a$ and $\uh_b$ denote the baseline directions of gradiometers $a$ and
$b$, respectively. In the long-wavelength limit the pattern functions
$F^{+,\times}$ are real, and the overlap functions take a simple form in
terms of the angular kernels
\be
  \mathcal A_{ab}(\kh)
  = F_a^+F_b^+ + F_a^\times F_b^\times,\qquad
  \mathcal B_{ab}(\kh)
  = F_a^+F_b^\times - F_a^\times F_b^+ ,
  \label{eq:kernels-AB}
\ee
namely
\be
  \gamma_I^{ab}(f)=\frac{1}{8\pi}\int d\Omega_{\kh}\,
  \mathcal A_{ab}(\kh)\,e^{2\pi i f\,\kh\cdot\Delta\bm x_{ab}/c},
  \qquad
  \gamma_V^{ab}(f)=-\frac{i}{8\pi}\int d\Omega_{\kh}\,
  \mathcal B_{ab}(\kh)\,e^{2\pi i f\,\kh\cdot\Delta\bm x_{ab}/c}.
  \label{eq:gamma-AB}
\ee
Intensity thus probes the symmetric combination of the two responses and
circular polarization the antisymmetric one. Since the response of each gradiometer is fixed by its single baseline
direction, both kernels can be written directly in terms of the baseline directions,
\begin{align}
  \mathcal A_{ab}(\kh)
  &=2\big(\uh_a\cdot P\cdot\uh_b\big)^2
   -\big(\uh_a\cdot P\cdot\uh_a\big)\big(\uh_b\cdot P\cdot\uh_b\big),
  \label{eq:A-baseline}\\
  \mathcal B_{ab}(\kh)
  &=2\big[\kh\cdot(\uh_a\times\uh_b)\big]\big(\uh_a\cdot P\cdot\uh_b\big),
  \label{eq:B-baseline}
\end{align}
where $P_{ij}=\delta_{ij}-\hat k_i\hat k_j$ projects onto the plane
transverse to $\kh$. Finally, when the noise in the two detectors is uncorrelated and dominates the
signal, the optimally filtered cross-correlation of a pair $(a,b)$ has
signal-to-noise ratio
\cite{Michelson:1987,Christensen:1992wi,Flanagan:1993ix,Allen:1997ad}
\be
  {\rm SNR}_{\rm cross}^2
  =2\,\tobs\int_0^\infty df\,
   \frac{|C_{ab}(f)|^2}
        {N_{aa}(f)\, N_{bb}(f)},
  \label{eq:rho--}
\ee
where $\tobs$ is the common observing time. Independent local gravity-gradient
noise (GGN) enters only the variance, through $N_{aa}N_{bb}$. GGN
that is correlated between the sites contributes instead to $N_{ab}$, and
biases the inferred signal unless it is modeled. The same cross-correlation
principle underlies stochastic searches with terrestrial laser interferometers
\cite{LVK:2021} and, with a different angular response, pulsar timing arrays
\cite{HellingsDowns:1983}.

\begin{figure}[htbp]
\centering
\includegraphics[width=\textwidth]{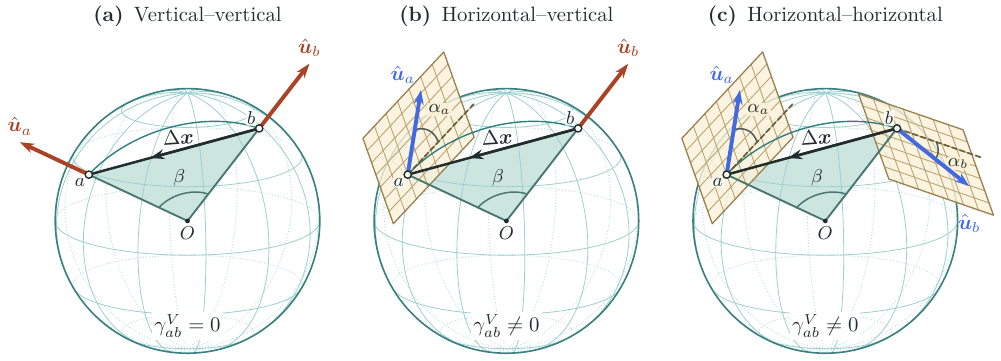}
\caption{Baseline geometry for (a) a vertical--vertical pair, (b) a
horizontal--vertical pair and (c) a horizontal--horizontal pair. All three
panels use the same sites $a$ and $b$, separated by the angle $\beta$ at the
Earth's center $O$. The shaded disk lies in the plane through $O$ and the
intersite chord $\Delta\bm{x}=\bm{x}_a-\bm{x}_b$. In (a), both baselines lie
in this plane, so the triple product
$(\uh_a\times\uh_b)\cdot\Delta\hat{\bm{x}}$ vanishes and
$\gamma_V^{ab}=0$. At each site, the yellow mesh shows the plane tangent to the
Earth's surface at $\bm{x}_a$ and $\bm{x}_b$.}
\label{fig:pair-baselines}
\end{figure}

The form of $\mathcal B_{ab}$ implies a simple selection rule for $V$. Under a
reflection of $\kh$ through the plane spanned by $\uh_a$ and $\uh_b$, the
projections $\kh\cdot\uh_a$ and $\kh\cdot\uh_b$ are unchanged, while
$\kh\cdot(\uh_a\times\uh_b)$ changes sign; hence $\mathcal B_{ab}$ is odd
(and $\mathcal A_{ab}$ even). If $\Delta\bm x_{ab}$ lies in that plane, the
propagation phase is even as well, the integrand of $\gamma_V^{ab}$ is odd,
and the circular-polarization overlap vanishes identically. A nonzero
$\gamma_V^{ab}$ therefore requires (see \cref{fig:pair-baselines})
\be
  \Delta\bm x_{ab}\cdot(\uh_a\times\uh_b)\neq0 ,
  \label{eq:noncoplanar}
\ee
i.e.\ the two baselines and their separation must be non-coplanar
(for parallel baselines $\mathcal B_{ab}$ vanishes identically).
This is the gradiometer counterpart of the blindness
of planar laser interferometers to an isotropic $V$. It also holds
beyond the long-wavelength limit, since the finite-size corrections to
the response of a single baseline depend on $\kh$ only through
$\kh\cdot\uh_a$, which is invariant under the reflection. In particular,
for a spherical Earth with radial detector axes, the two axes and the chord joining their sites are coplanar. Such a radial network has zero isotropic $V$ response. A measured departure from this ideal alignment would require evaluating the triple product for the surveyed axes.

% the orientations of their baselines and the angle $\beta$ that separates the two sites as seen from the Earth's center. 

\begin{figure}[htbp]
\centering
\includegraphics[width=\textwidth]{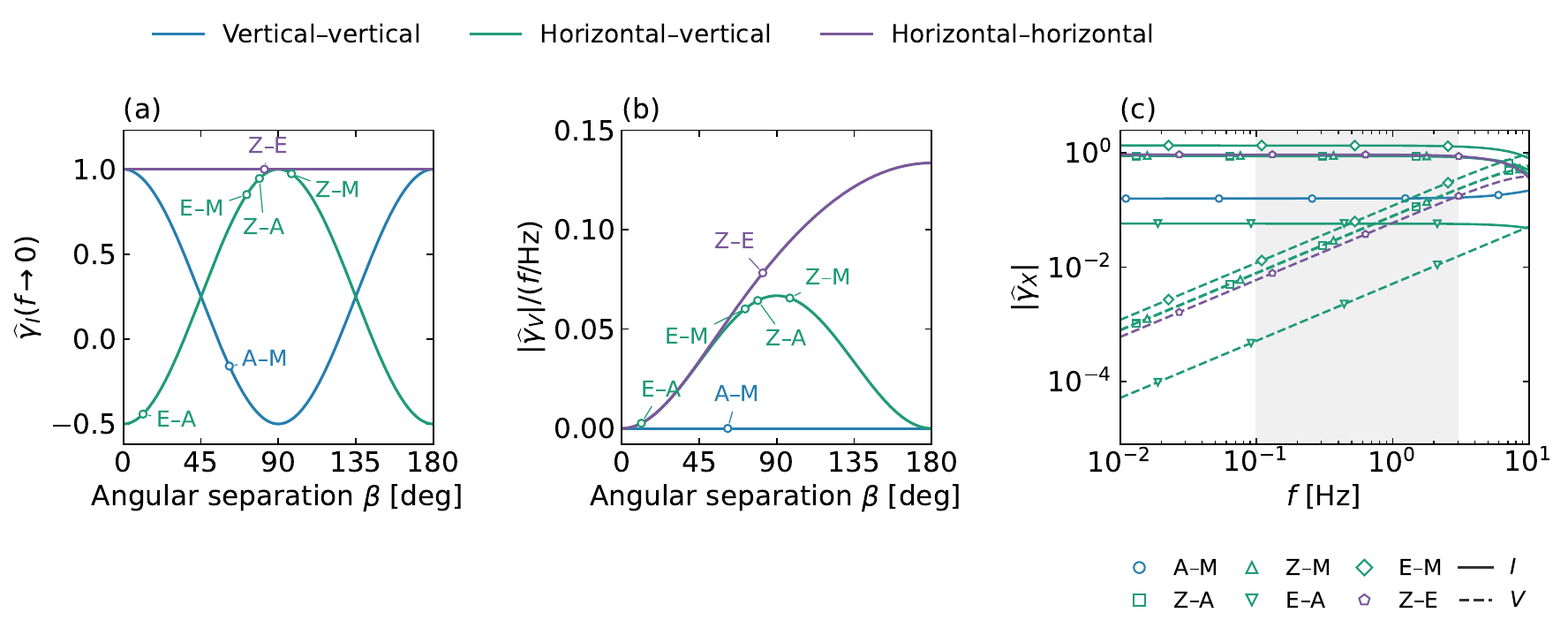}
\caption{Normalized geometric overlaps, $\widehat\gamma_X=(15/4)\gamma_X$. Left and middle panels give the largest signed leading $I$ overlap and largest absolute leading $V$ overlap per $f/{\rm Hz}$ over available azimuths for a single baseline at each site. The right panel shows $|\widehat\gamma_X|$ for all six site pairs. A, M, E and Z denote AION-km, MAGIS-km, ELGAR and ZAIGA, respectively. Solid curves show $I$ and dashed curves $V$. ELGAR uses the difference of its two arm averages, at $0^\circ$ or $45^\circ$ respectively from the great-circle bearing toward the partner, positive counterclockwise as viewed from above. ZAIGA uses the norm in the two-dimensional zero-sum subspace. The gray region spans 0.1--3\,Hz.}
\label{fig:geometry}
\end{figure}

Here we
derive the explicit forms of the overlap reduction functions  for the three possible configurations of a pair of
single-baseline detectors: (i)~vertical--vertical, (ii)~horizontal--vertical
and (iii)~horizontal--horizontal (see \cref{fig:pair-baselines}). We then
combine these results to treat the triangular ZAIGA array and the two-arm
ELGAR detector.  Figure~\ref{fig:geometry} shows the resulting normalized overlaps $\widehat{\gamma}_X^{ab}(f)\equiv(15/4)\gamma_X^{ab}(f)$.

\paragraph{(i)} For two vertical gradiometers on a spherical Earth,
the baseline directions are radial,
$\uh_a=\bm{x}_a/R_\oplus$ and $\uh_b=\bm{x}_b/R_\oplus$.
The chord joining the sites is therefore
$\Delta\bm{x}_{ab}=R_\oplus(\uh_a-\uh_b)$ and lies in the
plane spanned by the two baselines [\cref{fig:pair-baselines}(a)].
By \cref{eq:noncoplanar}, the Stokes $V$ overlap vanishes at
every frequency\footnote{This holds for geocentric-radial baselines on a spherical
Earth. Real plumb lines deviate from the geocentric radial by up to
$0.19^\circ$ (oblateness), plus much smaller local deflections of the
vertical. The residual is $|\Delta\hat{\boldsymbol{x}}\cdot(\uh_a\times\uh_b)|\lesssim7\times10^{-3}$ and
$|\gamma_V^{ab}|\lesssim5\times10^{-4}$ at 1~Hz, below $3\%$ of the overlap of an
optimally oriented horizontal--vertical pair, \cref{eq:gamma-hv-lowf}.},
\be
\gamma_V^{\text{v-v}}(f) =0.
\ee
A pair of vertical gradiometers separated by an angle $\beta$ on the Earth's surface ($\uh_a\cdot\uh_b=\cos\beta$) can measure the intensity of the background. Their separation is $|\Delta\bm x_{ab}|=2R_\oplus\sin(\beta/2)$, so the frequency dependence of the overlap function enters only through the dimensionless combination
\be
  \xi \equiv \frac{2\pi f}{c}\,|\Delta\bm x_{ab}|
  =\frac{4\pi fR_\oplus}{c}\,\sin\frac{\beta}{2}
  \simeq 0.27\,\Big(\frac{f}{1\,{\rm Hz}}\Big)\sin\frac{\beta}{2},
  \label{eq:small-sep-parameter}
\ee
where we used $\pi R_\oplus/c\simeq0.067\,{\rm Hz}^{-1}$. The exact overlap function is
\be
  \gamma_I^{\rm v\text{-}v}(f)
  =\frac12\cos^4\!\frac{\beta}{2}\;j_0(\xi)
  -\cos^2\!\frac{\beta}{2}\Big(1+3\sin^2\!\frac{\beta}{2}\Big)\frac{j_1(\xi)}{\xi}
  +\Big(\frac32+\sin^2\!\frac{\beta}{2}+\frac32\sin^4\!\frac{\beta}{2}\Big)\frac{j_2(\xi)}{\xi^2},
  \label{eq:gammaI-vv}
\ee
where $j_n$ are spherical Bessel functions. In particular, in the low-frequency limit, $\xi\ll 1$, the overlap function becomes frequency independent and is fixed by the relative orientation alone,
\be
  \gamma_I^{\rm v\text{-}v}\simeq\frac{2}{5}\Big(\cos^2\!\beta-\frac13\Big)
  =\frac{4}{15}\,P_2(\cos\beta),
  \label{eq:gammaI-vv-lowf}
\ee
up to corrections of order $\xi^2$  (see \cref{fig:geometry}(a)).

\paragraph{(ii)} In the case that the detector $a$ is horizontal, at azimuth $\alpha$, measured counterclockwise (seen from above) from the great-circle direction toward $b$, and $b$ is vertical, the pair is sensitive to both intensity and circular polarization. Writing $\sigma\equiv\sin^2(\beta/2)$, the overlap functions are
\begin{align}
  \gamma_I^{\rm h\text{-}v}(f)
  &=\frac12(1-\sigma)\big[(1+\sigma)\cos^2\!\alpha-1\big]\,j_0(\xi)
   +(1-\sigma)\big[1+(3\sigma-1)\cos^2\!\alpha\big]\,\frac{j_1(\xi)}{\xi}
   \nonumber\\
  &\quad
   +\frac12\big[1-5\sigma+(1-\sigma)(3\sigma-5)\cos^2\!\alpha\big]\,\frac{j_2(\xi)}{\xi^2},
  \label{eq:gammaI-hv}\\[4pt]
  \gamma_V^{\rm h\text{-}v}(f)
  &=-\frac14\,\sin2\alpha\,\sin\beta\,\cos\frac{\beta}{2}
   \left[\,j_1(\xi)+\frac{3\,j_2(\xi)}{\xi}\right],
  \label{eq:gammaV-hv}
\end{align}
with $\xi$ defined in \cref{eq:small-sep-parameter}. In the low-frequency limit, $\xi\ll1$, these reduce to
\be
  \gamma_I^{\rm h\text{-}v}\simeq\frac25\Big(\cos^2\!\alpha\,\sin^2\!\beta-\frac13\Big),
  \qquad
  \gamma_V^{\rm h\text{-}v}\simeq -\frac{4\pi fR_\oplus}{15\,c}\,\sin2\alpha\,\sin^2\!\beta
  \simeq -0.018\,\Big(\frac{f}{1\,{\rm Hz}}\Big)\sin2\alpha\,\sin^2\!\beta .
  \label{eq:gamma-hv-lowf}
\ee
The intensity response is again frequency independent and fixed by the relative orientation, whereas the response to circular polarization is first order in $\xi$ and grows linearly with frequency. It is maximal for $\alpha=45^\circ$ and $\beta=90^\circ$, and vanishes when the horizontal baseline lies in the great-circle plane ($\alpha=0$) or is perpendicular to it ($\alpha=90^\circ$), as well as for co-located or antipodal sites (see \cref{fig:geometry}(b)).

\paragraph{(iii)} Finally, let both baselines be horizontal, with azimuths $\alpha_a$ and $\alpha_b$ measured from the great-circle tangent in the direction $a\to b$, parallel-transported from $a$ to $b$, and with the same transverse direction at both sites. The overlap functions depend on the orientations through the three combinations
\begin{align}  \mu &\equiv\uh_a\cdot\uh_b=\cos\alpha_a\cos\alpha_b\cos\beta+\sin\alpha_a\sin\alpha_b, \\
p &\equiv\cos\alpha_a\cos\alpha_b\cos^2\!\frac{\beta}{2},
  \qquad  q\equiv\big(\cos^2\!\alpha_a+\cos^2\!\alpha_b\big)\cos^2\!\frac{\beta}{2},
  \label{eq:hh-invariants}
\end{align}
and, with $\sigma\equiv\sin^2(\beta/2)$ and $\xi$ defined in \cref{eq:small-sep-parameter}, are given by
\begin{align}
  \gamma_I^{\rm h\text{-}h}(f)
  &=\Big[\mu^2-2\mu p+\frac{p^2}{2}+\frac{q-1}{2}\Big]\,j_0(\xi)
   +\Big[1-q-2\mu^2+8\mu p-5p^2\Big]\,\frac{j_1(\xi)}{\xi}
   \nonumber\\
  &\quad
   +\Big[\frac12-\frac52\,q+\mu^2-10\mu p+\frac{35}{2}\,p^2\Big]\,\frac{j_2(\xi)}{\xi^2},
  \label{eq:gammaI-hh}\\[4pt]
  \gamma_V^{\rm h\text{-}h}(f)
  &=\sin\frac{\beta}{2}\,\sin(\alpha_a+\alpha_b)
   \bigg[\big(\sin\alpha_a\sin\alpha_b-\sigma\cos\alpha_a\cos\alpha_b\big)\,j_1(\xi)
   \nonumber\\
  &\qquad\qquad
   +\big((4-3\sigma)\cos\alpha_a\cos\alpha_b-\sin\alpha_a\sin\alpha_b\big)\,\frac{j_2(\xi)}{\xi}\bigg].
  \label{eq:gammaV-hh}
\end{align}
In the low-frequency limit, $\xi\ll1$, these reduce to
\be
  \gamma_I^{\rm h\text{-}h}\simeq\frac25\Big(\mu^2-\frac13\Big),
  \qquad
  \gamma_V^{\rm h\text{-}h}\simeq\frac{8\pi fR_\oplus}{15\,c}\,(1-\cos\beta)\,\sin(\alpha_a+\alpha_b)\,\mu ,
  \label{eq:gamma-hh-lowf}
\ee
with $8\pi R_\oplus/(15\,c)\simeq0.036\,{\rm Hz}^{-1}$  (see \cref{fig:geometry}(b)). As in case (ii), the intensity response is frequency independent and fixed by the relative orientation, while the response to circular polarization is first order in $\xi$ and grows linearly with frequency. It vanishes for co-located sites, for mirror-symmetric orientations $\alpha_a+\alpha_b=0$ or $\pi$ (which include two baselines along the great circle and two baselines transverse to it), and, at leading order in $\xi$, for orthogonal baselines, $\mu=0$.  Its magnitude
need not increase monotonically at fixed azimuths. The low-frequency maximum over orientations occurs for antipodal sites with $\alpha_a+\alpha_b=\pi/4$ or $3\pi/4$, where $|\gamma_V^{\rm h\text{-}h}|\simeq0.036\,(f/1\,{\rm Hz})$, twice the maximum of the horizontal--vertical pair. The intensity response is largest for parallel or antiparallel baselines, $|\mu|=1$, for which $\gamma_I^{\rm h\text{-}h}\simeq 4/15$. This maximum can be attained at any separation by taking both baselines transverse to the great circle, $\alpha_a=\alpha_b=\pi/2$, in which case $\gamma_V^{\rm h\text{-}h}$ vanishes at all frequencies. The response to circular polarization is largest for antipodal sites, $\beta=\pi$, where $\mu=-\cos(\alpha_a+\alpha_b)$ and $\gamma_V^{\rm h\text{-}h}$ is proportional to $\sin[2(\alpha_a+\alpha_b)]$ at leading order in $\xi$. 

The orientations that maximize the low-frequency response to circular
polarization are summarized in \cref{tab:optimal-baseline-orientations},
together with configurations that isolate either $I$ or $V$.
For the H--V and H--H pairs, the two mirror-related optimal orientations
also allow $I$ and $V$ to be separated at all frequencies by taking the
half-sum and half-difference of their cross-correlations, respectively. 
This separation requires both calibrated mirror configurations
and their noise covariance. At the individual angles labeled
pure $V$, the residual intensity overlaps are
$2\xi^2/315$ for H--V and $4\xi^2/315$ for H--H,
up to corrections of order $\mathcal{O}(\xi^4)$.

\begin{table}[htbp]
\centering
\small\renewcommand{\arraystretch}{1.4}
\begin{tabular*}{\textwidth}{@{\extracolsep{\fill}}lccc@{}}
\hline
Pair & Angles optimal for $V$ & Pure $V$ ($\xi\ll1$) & Maximal leading $I$, pure $I$ \\
\hline
V--V
  & $\gamma_V=0$ for all $\beta$
  & None
  & $\beta=0$ or $\pi$ \\[3pt]
H--V
  & $\beta=\pi/2 , \, \alpha=\pm\pi/4$
  & $\beta=\pi/2, \, \alpha=\theta_*=\cos^{-1}(1/\sqrt{3})$
  & $\beta=\pi/2, \, \alpha=0$ \\[3pt]
H--H
  & $\beta=\pi, \, 
      \alpha_a+\alpha_b=\pi/4 \pmod{\pi/2}$
  & $\beta=\pi, \,
      (\alpha_a,\alpha_b)=(0,\theta_*)$
  & $\text{any }\beta, \, \alpha_a=\alpha_b=\pi/2$ \\
\hline
\end{tabular*}
\caption{Optimal low-frequency orientations for vertical--vertical (V--V),
horizontal--vertical (H--V), and horizontal--horizontal (H--H) baseline
pairs. The angle $\beta$ is the angular separation of the sites, and
$\alpha$, $\alpha_a$, and $\alpha_b$ are horizontal azimuths measured
from the great-circle tangent. The angle
$\theta_*$
is the acute angle
between the two unoriented baseline axes for which the leading intensity
response vanishes ($\mu^2=1/3$). The pure-$V$ configurations realize
this angle with $\gamma_V\ne0$. The pure-$I$ configurations have
$\gamma_V=0$ at all frequencies and attain $\gamma_I\simeq4/15$
for $\xi\ll1$.}
\label{tab:optimal-baseline-orientations}
\end{table}

\subsection{Noise budget}\label{sec:ggn}

An atom gradiometer measures the phase difference between two AIs interrogated by the same laser pulses. In an ideal
single-photon gradiometer, fluctuations in the emission phase of each
shared pulse cancel in the differential readout. A mismatch between
the two AIs can spoil this cancellation. In a two-photon gradiometer,
finite light travel time also couples laser frequency noise to the
differential phase~\cite{MAGIS-100:2021etm,Canuel:2019abg}. For ZAIGA, the design study discusses locking the interrogation laser to a high-finesse cavity to reduce its frequency noise below atom shot noise. It also describes how differencing two baselines can suppress the passive-laser noise they share~\cite{Zhan:2019quq}. We assume that residual laser frequency noise is subdominant in the ZAIGA readouts used below and omit it from the forecast. We consider atom shot noise and gravity-gradient noise (GGN).
Seismic and atmospheric density fluctuations perturb the local
gravitational field and can induce a differential acceleration along
the baseline that mimics a GW~\cite{Saulson:1984yg,Hughes:1998pe,Harms:2015zma,Junca:2019xvh,Badurina:2022ngn,Carlton:2024lqr}.
In our forecasts we include only the Rayleigh-wave contribution to GGN
and neglect residual technical noise. Assuming that atom shot noise
and GGN are uncorrelated, the one-sided phase-noise power spectral
density (PSD) of readout $a$ is $N_{aa}(f)=\dphi_a^2+N_{aa}^{\rm GGN}(f)$.
The corresponding strain-referred amplitude spectral density (ASD) is
\be
  r_a(f)\equiv\frac{\sqrt{N_{aa}(f)}}{|\mathcal T_a(f)|},
  \qquad
  r_a^2(f)=\big[r_a^{\rm shot}(f)\big]^2+
           \big[r_a^{\rm GGN}(f)\big]^2 .
  \label{eq:r-def}
\ee
For an array, the same channel weights must enter the GW response
and the noise calculation, including the covariance between channels
(Appendix~\ref{app:noise}).

\paragraph{Atom shot noise.}
We take the shot noise to be white in phase and uncorrelated between
independent atom samples~\cite{Itano:1993oyw}. Here $\dphi_a$ denotes
the differential phase-noise ASD due to atom shot noise.
If the reported ASD applies to one endpoint, differencing two independent equal-noise endpoints increases it by $\sqrt{2}$, as in \cref{eq:dphi}. A quoted differential ASD already includes this factor.
Using \cref{eq:Q-lw}, we obtain
\be
  r_a^{\rm shot}(f)=\frac{\dphi_a}{|\mathcal T_a(f)|}.
  \label{eq:shot}
\ee
The pulse sequence determines the low-frequency slope. For a
three-pulse Mach--Zehnder sequence, $|\mathcal T_a|\propto f^2$
at $fT_a\ll1$, so $r_a^{\rm shot}\propto f^{-2}$. For ELGAR,
the four pulses are separated by $T_a,2T_a,T_a$, giving
$|\mathcal T_{\rm ELGAR}|\propto
|\sin(2\pi fT_a)|\sin^2(\pi fT_a)$~\cite{Canuel:2019abg}.
It follows that $r_{\rm ELGAR}^{\rm shot}\propto f^{-3}$ at
$fT_a\ll1$. The GW response vanishes at $f=m/(2T_a)$ for positive
integers $m$. At these frequencies the fixed sequence carries no GW
information, and the phase-domain expression in \cref{eq:rho--}
avoids division by zero.

\paragraph{Rayleigh-wave gravity-gradient noise.}
Following Refs.~\cite{Badurina:2022ngn,Badurina:2021rgt}, we model
the seismic field as an isotropic superposition of uncorrelated Rayleigh
waves with speed $c_R=3~{\rm km\,s^{-1}}$ in a homogeneous elastic
half-space of density $\rho_0=2700~{\rm kg\,m^{-3}}$ and Poisson
ratio $0.25$. We use Peterson's New Low-Noise Model (NLNM) and New
High-Noise Model (NHNM) as benchmarks for the vertical ground-acceleration
PSD $P_{\ddot z}(f)$~\cite{Peterson:1993nlnm}. In each case we attribute
the full vertical surface-displacement ASD,
$S_z^{1/2}(f)=\sqrt{P_{\ddot z}(f)}/(2\pi f)^2$, to Rayleigh waves.

Let $D_a$ denote the distance between the two AIs and $z_i$ their
depths below the surface. For a vertical gradiometer $D_a=\Delta z_a$,
which can be smaller than the full instrument length $L_a$.
For a horizontal array $D_a$ is the baseline of an individual
gradiometer. With $k_R=2\pi f/c_R$, the near-surface, long-wavelength
approximation requires $k_R D_a\ll1$ and $k_R z_i\ll1$ at both endpoints.
In this limit, the strain-referred GGN of a single gradiometer is
\be
  r_a^{\rm GGN}(f)
  \equiv\frac{\sqrt{N_{aa}^{\rm GGN}(f)}}{|\mathcal T_a(f)|}
  \simeq\kappa_a\,\frac{4\pi G\rho_0\,S_z^{1/2}(f)}{2\pi f\,c_R}.
  \label{eq:ggn-lowf}
\ee
The dimensionless coupling $\kappa_a$ includes the angular average
over Rayleigh-wave propagation directions. For the adopted elastic
parameters, $\kappa_a\simeq1.66$ for a vertical gradiometer and
$\kappa_a\simeq0.46$ for a horizontal one
(Appendix~\ref{app:ggn-model}). Where the acceleration ASD is locally
flat, $S_z^{1/2}\propto f^{-2}$ and \cref{eq:ggn-lowf} gives
$r_a^{\rm GGN}\propto f^{-3}$.

For $D_a=1$~km, $k_R D_a=1$ at $f=c_R/(2\pi D_a)\simeq0.48$~Hz.
The long-wavelength approximation therefore covers only part of the
analysis band. Figure~\ref{fig:budget-single} shows the finite-geometry
model of Appendix~\ref{app:ggn-model}. The minima in the horizontal
GGN curves arise from cancellations in the half-space response and
depend on the assumed depth and local elastic properties.

\begin{figure}[htbp]
\centering
\includegraphics[width=\textwidth]{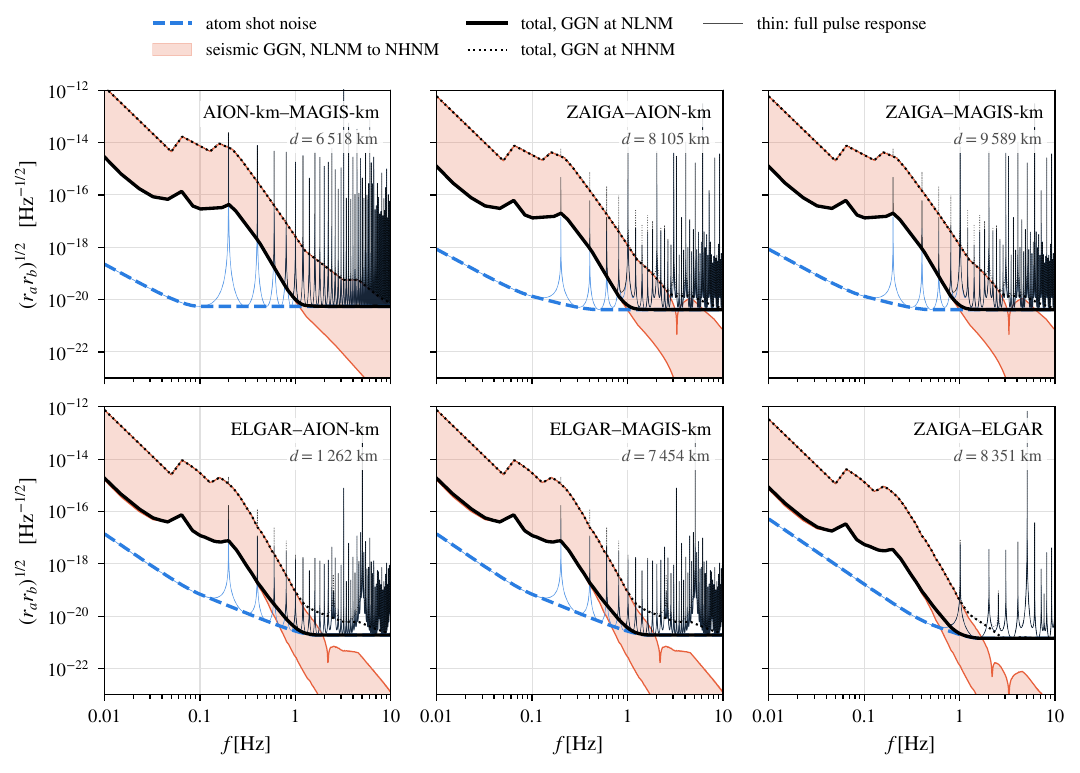}
\caption{Geometric mean of the strain ASDs for the six km-scale pairs in case~1, with $d$ the chord distance between the sites. Dashed blue is shot noise. Red shading spans the Rayleigh-only NLNM and NHNM predictions. The solid and dotted black curves include shot noise and Rayleigh noise for the NLNM and the NHNM, respectively. Thick curves use the envelope of each pulse response above its first maximum. The thin curves use the full fixed-sequence response employed in the sensitivity integrals. Its zeros produce narrow peaks in strain-referred noise. Every noise curve uses the same differential or array readout as its GW signal.}
\label{fig:budget-pairs}
\end{figure}

\paragraph{Noise in a detector pair.}
We define the signal and noise cross-spectra with the complex
conjugate on the second readout, as in \cref{eq:signal-cross}.
Assuming that the signal and noise are independent, the expectation
value of the measured phase cross-spectrum is $C_{ab}+N_{ab}$.
For the forecasts we set $N_{ab}=0$ between distinct sites. The
cross-spectrum then provides an unbiased estimate of $C_{ab}$.
In the weak-signal limit, \cref{eq:rho--} becomes
\be
  {\rm SNR}_{\rm cross}^2
  =2\,\tobs\int_{\mathcal B} df\,
   \frac{\big|\gamma_I^{ab}(f)\,I(f)+\gamma_V^{ab}(f)\,V(f)\big|^2}
        {r_a^2(f)\,r_b^2(f)} .
  \label{eq:pair-budget}
\ee
Here $\tobs$ is the coincident observing time and
$\mathcal B=[0.01,10]~{\rm Hz}$ is the analysis band.
Equation~\eqref{eq:pair-budget} gives the optimal SNR for a specified
signal template. In each frequency bin a single cross-spectrum probes
$\gamma_I^{ab}I+\gamma_V^{ab}V$. A nonzero $\gamma_V^{ab}$ gives
sensitivity to circular polarization. Recovering both components
generally requires linearly independent responses or distinguishable
spectral templates. A physical background satisfies $|V|\leq I$.
All quoted thresholds are unit-SNR forecasts evaluated at zero signal. For independent frequency samples of stationary Gaussian data, with aligned transfer phases and $P_{ij}=N_{ij}+C_{ij}$ in a common calibration, the real cross-spectrum has variance $[P_{aa}P_{bb}+\operatorname{Re}(P_{ab}^2)]/(2\tobs\Delta f)$. Subtracting a known mean intensity from the cross-spectrum leaves its contribution to $P_{aa}$ and $P_{bb}$. A physical source with appreciable auto-power requires this signal-dependent covariance, including covariance between channels if fitted jointly~\cite{Allen:1997ad,Romano:2016dpx}. For instance, a flat, maximally polarized signal at the ELGAR--AION-km case~1 shot-noise-limited $V$ threshold would give $C_{aa}/N_{aa}\simeq8.5$ for AION-km at 0.1\,Hz. Using the signal-dependent variance for this source gives $\mathrm{SNR}=0.85$ at the plotted amplitude and $\mathrm{SNR}=1$ at $h^2|\Omega_V|=7.28\times10^{-7}$. Shot-noise entries of Table~\ref{tab:scen} that lie in this regime are marked there.
Figures~\ref{fig:budget-pairs} and~\ref{fig:budget-pairs-ext}
(Appendix~\ref{app:pairs}) show the geometric mean $(r_a r_b)^{1/2}$
for the six kilometer-scale pairs and for pairs involving a
$100$~m-scale detector, respectively. Its fourth power is the noise
denominator in \cref{eq:pair-budget}. The overlap functions
determine how strongly each pair responds to the GW signal.
The figures and integrals retain the nulls of each fixed pulse sequence. The phase-domain integrand is zero at an exact response null. The one-year coincident exposure assumes a common usable band up to 10\,Hz, corresponding to an effective sampling rate of at least 20\,Hz with appropriate anti-alias filtering. Long interrogation times would require overlapping/interleaved shots or another readout of equivalent bandwidth. A different live time or sampling filter changes the integration weights.

Writing $\eta_a=r_a^{\rm shot}$ and $g_a=r_a^{\rm GGN}$, we find
\[
 \frac{(r_a r_b)^{1/2}}{(\eta_a\eta_b)^{1/2}}
 =
 \left[\left(1+\frac{g_a^2}{\eta_a^2}\right)
       \left(1+\frac{g_b^2}{\eta_b^2}\right)\right]^{1/4}.
\]
The seismic-only and shot-noise-only pair curves cross when
$g_a g_b=\eta_a\eta_b$. At that frequency GGN can still dominate one
readout. Both readouts are shot-noise dominated only when
$\max(g_a/\eta_a,g_b/\eta_b)<1$. At the crossing the total pair ASD
is at least $\sqrt{2}$ times the shot-noise-only pair ASD, with equality
only if $g_a=\eta_a$ and $g_b=\eta_b$.

Correlated GGN would also contribute to the measured cross-spectrum and
bias the inferred GW signal. We form GW cross-correlations
between distinct sites. Within a gradiometer or array, spatial
correlations enter the noise of the readout itself
(Appendix~\ref{app:onesite}). For a diffuse, azimuthally isotropic
Rayleigh field in the plane-wave model, the normalized complex
cross-spectrum of distant sites has an oscillatory contribution with
an envelope of order $(k_R\ell_{ab})^{-1/2}$. Here $\ell_{ab}$ is the
surface propagation distance. Frequency averaging can suppress this
contribution when the filter varies slowly on the scale
$c_R/\ell_{ab}$ (Appendix~\ref{app:distant}). A directional wave
instead accumulates phase $k_R\ell_{ab}\cos\theta$ in the planar
approximation, where $\theta$ is its angle to the line joining the
sites. Near broadside, this phase varies slowly with frequency. 
For a strain-calibrated environmental cross-spectrum
$N^{(h)}_{ab}$, the bias in units of the statistical error for a
single-amplitude template $M_X$ is

\[
 \begin{gathered}
 \frac{|b_X|}{\sigma_X}
 =\frac{|(M_X|N^{(h)}_{ab})_{ab}|}{\sqrt{(M_X|M_X)_{ab}}}, \quad \quad
 (A|B)_{ab}=2\tobs\,{\rm Re}\!
 \int_{\mathcal B}\!df\,\frac{A^*(f)B(f)}{r_a^2(f)r_b^2(f)} .
 \end{gathered}
\]
Here $M_X$ is the GW cross-spectrum per unit amplitude
of the $I$ or $V$ template, in the same phase convention as $N^{(h)}_{ab}$. With the cross-spectrum convention $C_{ab}=\langle ab^*\rangle$ (up to the common spectral normalization), $N^{(h)}_{ab}=N_{ab}/(\mathcal T_a\mathcal T_b^*)$ and $N^{(h)}_{aa}=r_a^2$.
The estimate assumes weak correlations in the variance. It requires
the complex environmental cross-spectrum, which the individual and
pair noise ASDs do not determine.
The forecasts assume that transfer phases are calibrated and that the environmental cross-spectrum between sites is zero. No site-pair measurement enters this assumption. In particular, sensitivity for the short Rustrel--CERN pair is conditional on bounding the projection above with coincident environmental data.
\paragraph{Mitigation of GGN.}
Four measures for reducing GGN are discussed in the literature
(Appendix~\ref{app:mitigation}). \emph{Coherent subtraction} can be
implemented by using a Wiener filter to estimate GGN from auxiliary seismic
measurements and subtracting that estimate from the detector
data~\cite{Harms:2015zma,Harms:2013raa}. A related approach compares
readouts from additional atom interferometers along the same
baseline~\cite{Badurina:2022ngn}. \emph{Site selection} can substantially
reduce GGN, with Peterson's low- and high-noise models yielding GGN
amplitudes that differ by factors of roughly $50$--$300$
over $0.03$--$1$~Hz for the same seismic response. Where GGN dominates
both readouts, multiplying both GGN ASDs by $A$ raises the energy-density
threshold in that frequency bin by $A^2$. The broadband threshold follows
from the integral in \cref{eq:pair-budget} and scales as
$\tobs^{-1/2}$ for stationary, uncorrelated noise.

\emph{Long baselines and gradiometer arrays}~\cite{Chaibi:2016dze,Canuel:2019abg,Canuel:2020cxs}
exploit the spatial variation of seismic gravity noise.
ELGAR, for example, places $80$ gradiometers of baseline $16.3$~km at
$200$~m intervals along each $32.1$~km arm~\cite{Canuel:2019abg}.
For a readout $y=\boldsymbol{w}^{\dagger}\boldsymbol{y}$ formed from
individual gradiometer outputs, the noise PSD is
$\boldsymbol{w}^{\dagger}\boldsymbol{S}\boldsymbol{w}$, where
$\boldsymbol{S}$ is their noise cross-spectral matrix. The same weights
must act on the individual GW responses when evaluating $\gamma_I$ and
$\gamma_V$. A single gradiometer, an average along one arm, and the
difference of the two arm averages therefore have distinct responses.
\emph{Depth} attenuates Rayleigh GGN on the characteristic
scale $k_Rz\sim1$, corresponding to $f\simeq0.48$~Hz at $z=1$~km for
the adopted $c_R$. Changing $c_R$ also changes the depth and baseline
dependence of the Rayleigh response. Because the achievable level of GGN suppression remains uncertain, we use
the shot-noise limit as a benchmark and separately forecast the sensitivity
with unmitigated Rayleigh-wave GGN under the NLNM.
Both are conditional sensitivities. Atmospheric GGN, seismic body-wave
GGN and residual technical noise are omitted. A fixed pulse sequence
has zero GW sensitivity at its exact response nulls. If several pulse
tunings are combined, their contributions to $\mathrm{SNR}^2$ must be
weighted by the coincident observing time in each configuration.

%----------------------------------------------------------------

\section{Sensitivity of terrestrial pairs to cosmological gravitational waves}\label{sec:sens}

In this section, we forecast the sensitivity of terrestrial atom-interferometer pairs to the intensity and circular polarization of an isotropic gravitational-wave background, using a separate pair and component for each forecast. We compute these sensitivities using the overlap functions derived in
Sec.~\ref{sec:earth} and the noise budgets presented in Sec.~\ref{sec:ggn}. For $X=I,V$, we normalize each power law $h^2|\Omega_X(f)|=A_\alpha(f/f_*)^\alpha$ to yield $\mathrm{SNR}=1$ in one year of coincident data over $0.01$--$10$~Hz, using \cref{eq:pair-budget} in the weak-signal limit with uncorrelated site noise. Here $h=H_0/(100\,\mathrm{km\,s^{-1}\,Mpc^{-1}})$. The upper envelope over $\alpha$ defines the power-law-integrated (PLI) curve~\cite{Thrane:2013oya}.  For primordial modes inside the horizon at big bang nucleosynthesis (BBN), we use the integrated radiation-density constraint
\[
 \int h^2\Omega_I(f)\,\mathrm{d}\ln f
 \lesssim \frac{7}{8}\left(\frac{4}{11}\right)^{4/3}h^2\Omega_\gamma\Delta N_{\rm eff}
 \simeq 5.6\times10^{-6}\Delta N_{\rm eff},
\]
where $\Omega_\gamma$ is the photon density parameter today.
The combined BBN, CMB and BAO constraint gives
$\Delta N_{\rm eff}<0.107$ at $95\%$ confidence
level~\cite{Goldstein:2026iuu}. A flat spectrum confined to a
logarithmic interval of width $\Delta\ln f$ therefore satisfies
$h^2\Omega_I\lesssim 6.0\times10^{-7}/\Delta\ln f$.
We plot $5.6\times10^{-7}$ for the rounded benchmark $\Delta N_{\rm eff}=0.1$ and $\Delta\ln f=1$. A flat primordial signal extending across our entire band has $\Delta\ln f=\ln 1000$, giving $8.1\times10^{-8}$ for the same benchmark. The plotted level is a visual reference. A proposed spectrum must satisfy the integral over its full support, and $|\Omega_V|\leq\Omega_I$.

Both 100\,m and km vertical references combine target parameters whose nominal single-loop trajectories exceed the shaft length. Sections~\ref{sec:vertical-100} and~\ref{sec:vertical-km} apply the same spatial constraint to both scales. In case~1 the maximum packet separation within one vertical AI is nearly the inter-ensemble spacing: $n_av_{\rm rec}T_a/D_a\simeq1$ at all three shaft lengths. As the vertical-detector response in \cref{eq:Q-lw} assumes that the wave-packet separation is small compared with the baseline, we take this response to be a
benchmark for this case. For two identical fountains displaced by $D_a$, the difference of their arm-dependent quadratic tidal potentials is proportional to $2D_a(z_+-z_-)$, since the terms quadratic in the packet coordinates cancel. Establishing the full response at these excursions also requires the laser and separation phases along the moving trajectories. The resulting settings satisfy the idealized trajectory bounds; operation at the assumed noise also depends on clearances, pulse fidelity, atom survival, sampling and duty cycle.

\subsection{Sensitivity of 100~m-scale detectors}
\label{sec:vertical-100}

In a vertical gradiometer, increasing the separation $\Delta z_a$
between the two AIs strengthens the GW response for a fixed pulse
sequence, but leaves less room for the atoms to travel. If the shaft
has length $L_a$ and the two fountains follow identical trajectories
displaced vertically by $\Delta z_a$, the height available to each
fountain is $H_a=L_a-\Delta z_a$. To determine which pulse sequences fit within this height, we first
consider the motion of the two wave packets within a single AI.
In the instantaneous-pulse approximation, the beam splitter gives
the packets a relative momentum $n_a\hbar k$. They reach their
maximum separation at the first mirror, a time $\tau_a$ after the
beam splitter,
\begin{equation}
 \delta\ell_a=n_a v_{\rm rec}\tau_a,\qquad
 v_{\rm rec}=\frac{\hbar k}{m}\simeq6.6\,\mathrm{mm\,s^{-1}},
 \label{eq:packet-sens}
\end{equation}
where $m$ is the atomic mass and $k=2\pi/\lambda$ for the
$698$~nm clock transition of $^{87}\mathrm{Sr}$. As the packets
separate and recombine, their midpoint follows a ballistic trajectory.
The required fountain height therefore extends from the lowest point
reached by either packet to the highest. Writing $z_{a,\pm}(t)$ for
the two packet heights, the spatial constraint is
\begin{equation}
 W_a=\max_{t,\pm}z_{a,\pm}(t)-\min_{t,\pm}z_{a,\pm}(t)\leq H_a .
 \label{eq:extent-sens}
\end{equation}

For a single diamond (loop) of duration $2\tau_a$, the launch velocity that
minimizes $W_a$ places the beam splitter and recombiner at the same
height. Halfway through the sequence, at the mirror pulse, the
midpoint has risen by $g\tau_a^2/2$ and the packets lie a distance
$\delta\ell_a/2$ above and below it. The minimum fountain height
and the corresponding constraint on the pulse sequence are thus
\begin{equation}
 W_{a,\min}^{(1)}
 =\max\left\{\delta\ell_a,\frac{g\tau_a^2+\delta\ell_a}{2}\right\},
 \qquad
 n_a v_{\rm rec}\tau_a\leq\min\{H_a,2H_a-g\tau_a^2\}.
 \label{eq:one-sens}
\end{equation}
For the nominal LMT order $n_0=4\times10^4$ and $\tau_a=T_a$,
the wave-packet separation alone is about $370$~m for AION-100
and MAGIS-100 ($T_a=1.4$~s) and $660$~m for AICE ($T_a=2.5$~s).
In each case, a single diamond would exceed the full shaft length.
The same constraint also matters for longer vertical instruments.
At $T_a=5$~s, the packets separate by $1320$~m, leaving at most
$680$~m between the two AIs in a $2$~km shaft. For horizontal
instruments, the available height instead constrains the free fall
transverse to the baseline.

We combine selected targets from AION, MAGIS-100 and AICE for a common comparison~\cite{Badurina:2019hst,MAGIS-100:2021etm,Arduini:2026vxb}. The resulting nominal sequence need not correspond to a published operating mode. Spatial extent and atom loss restrict the accessible response~\cite{Schach:2025jmp}. For example, taking $\Delta z_a=109$~m in a $140$~m shaft leaves $31$~m, while the midpoint alone rises $30.66$~m at $T_a=2.5$~s. For disjoint observing intervals $s$ with independent noise, a fixed signal template gives
\begin{equation}
 \mathrm{SNR}^2=2\sum_s t_s\int_{\mathcal B}\mathrm{d}f\,
 \frac{|\gamma_I^{ab}I+\gamma_V^{ab}V|^2}{r_{a,s}^2(f)r_{b,s}^2(f)},
 \qquad \sum_s t_s=\tobs .
 \label{eq:scan-sens}
\end{equation}
Here $t_s$ is the coincident time at a specified pair of settings. Using the best tuning at each frequency for the entire observation would overestimate sensitivity when those tunings are mutually exclusive. For the three modified sequences we choose $\Delta z_a=H_a=L_a/2$. In case 1 the recoil bound implies $n_a\Delta z_a\leq H_a(L_a-H_a)/(v_{\rm rec}T_a)$. The equal split attains the continuous upper bound when $gT_a^2\leq L_a/2$, as here. This argument assumes fixed phase noise and neglects end clearances.
\newline
\textit{i) Nominal combined reference.}
We use a single diamond with the quoted LMT target $n_0=4\times10^4$,
the interrogation time $\tau_a=T_a$ adopted in this work, and the
reference AI separation $\Delta z_{a,0}$. In the zero-transit-time
limit, the response magnitude is
$2n_0 k\Delta z_{a,0}\sin^2(\pi fT_a)$.
This configuration violates \cref{eq:extent-sens} for all three
instruments. We retain it as a common reference to quantify how fitting
the atomic trajectories within each shaft changes both the sensitivity
and the frequency at which it is greatest.
\newline
\textit{ii) Case 1.} At fixed $T_a$ we take the largest integer $n_a^{(1)}$ allowed by \cref{eq:one-sens}. In the zero-transit-time approximation, for white differential phase noise of unchanged amplitude, the strain noise at frequencies of nonzero response increases by the constant factor
\begin{equation}
 F_a=\frac{n_0\Delta z_{a,0}}{n_a^{(1)}\Delta z_a}.
 \label{eq:rescale-sens}
\end{equation}
\textit{iii) Case 2a.} We keep $n_0$ and use one diamond of duration $2\tau_a$, with $\tau_a=H_a/(n_0v_{\rm rec})$ for these shafts. The first maximum moves to $1/(2\tau_a)$. At $fT_a\ll1$ the response relative to nominal tends to $(\Delta z_a/\Delta z_{a,0})(\tau_a/T_a)^2$.
\newline
\textit{iv) Case 2b.} We keep $n_0$ and repeat $Q_a$ diamonds with mirror operations at every $j\tau_a$ for $1\leq j\leq2Q_a-1$~\cite{Graham:2016plp}. In the same approximation,
\begin{equation}
 |\mathcal T_a^{(Q_a)}(f)|=2n_0 k\Delta z_a\sin^2(\pi f\tau_a)
 \left|\sum_{j=0}^{Q_a-1}e^{4\pi i f j\tau_a}\right|.
 \label{eq:sum-sens}
\end{equation}
The finite sum removes apparent singularities of the sine quotient. Its terms add coherently at $f_{r,a}=1/(2\tau_a)$, giving $|\mathcal T_a|=2Q_a n_0 k\Delta z_a$. For large $Q_a$ the full width at half maximum is approximately $1.21 f_{r,a}/Q_a$ in amplitude and $0.886 f_{r,a}/Q_a$ in power.

With mirrors only at odd multiples of $\tau_a$, successive terms acquire a factor $(-1)^j$. At $1/(4\tau_a)$ the sum has magnitude $Q_a$ but the single-diamond factor is $1/2$. For $Q_a=2$ the frequency dependence reduces to that of ELGAR. The single-diamond factor shifts the maxima away from this phase-matching frequency. In the single-link model of Refs.~\cite{Graham:2016plp,Schach:2025jmp}, a light time $t_\ell$ replaces $\sin^2(\pi f\tau_a)$ by
\[
 \left|\sin(\pi f\tau_a)\sin\!\big(\pi f[\tau_a-(n_0-1)t_\ell]\big)
 \,\mathrm{sinc}(\pi f n_0 t_\ell)\right|,\qquad \mathrm{sinc}(x)=\sin(x)/x .
\]
At low frequency the ratio tends to $1-(n_0-1)t_\ell/\tau_a$ for positive effective time. For $\tau_a=0.165$~s and $t_\ell=50\,\mathrm{m}/c$ the reduction is about $4\%$. We use zero transit time for the sequence comparison and give a finite-delay km example in \cref{tab:km-sens}. A design forecast must specify the optical geometry.

We impose $Q_a\tau_a\leq T_a$ as a duration budget. To compute the required height, suppress the detector index and set $u=t-2j\tau$ in diamond $j=0,\ldots,Q-1$, with $0\leq u\leq2\tau$. For a freely falling midpoint and symmetric momentum exchange, the optimal upper and lower trajectories are
\begin{equation}
 z_\pm(t)=\frac{g}{2}t(2Q\tau-t)\ \pm\
 \frac{n v_{\rm rec}}{2}\min(u,2\tau-u).
 \label{eq:trajectory-sens}
\end{equation}
Indeed, changing the midpoint launch velocity by $v$ adds $vt$ to both paths. The extent is convex in $v$, since it is a maximum of affine height differences, and even by time reversal. It is therefore minimized at $v=0$ relative to \cref{eq:trajectory-sens}.

For $nv_{\rm rec}/2\geq g\tau$, the upper packet reaches its maximum at the mirror nearest the midpoint of the sequence. The minimum occurs at an endpoint or at the first or last mirror. Writing $\epsilon_Q=0$ for odd $Q$ and $1$ for even $Q$ gives
\begin{equation}
 W_{\min}^{(Q)}=
 \frac{g(Q^2-\epsilon_Q)\tau^2+\delta\ell}{2}
 -\min\left\{0,\frac{g(2Q-1)\tau^2-\delta\ell}{2}\right\}.
 \label{eq:multi-sens}
\end{equation}
For $Q=1$ \cref{eq:one-sens} holds without the velocity restriction. \cref{tab:vertical-settings} illustrates matched resonances. The $Q_a=8$ example leaves only $3.0$~cm in total. Case 2a exhausts the available height. In the counting convention $N_p=2Q_a(2n_a-1)+1$~\cite{Schach:2025jmp}, case 1 needs $1.70$--$2.16\times10^4$ pulses, case 2a needs $159999$, and case 2b needs $1.28$--$2.40\times10^6$. For independent loss probability $p$ per pulse the surviving fraction is $(1-p)^{N_p}$. Retaining half the atoms requires $p\lesssim\ln 2/N_p$, about $4.3\times10^{-6}$ in case 2a and $2.9\times10^{-7}$ at $Q_a=15$. These illustrative requirements do not include contrast loss or changes in cycle time.
The pulse-count range for case~2b refers to the vertical pairs in \cref{tab:vertical-settings}. The AICE--ELGAR example below uses $Q_a=16$ and requires $2{,}559{,}969$ pulses. The integer bounds here allow odd $n_a$, for which one arm can remain excited between pulse groups. Imposing the even-$n_a$ sequence of Ref.~\cite{Schach:2025jmp} gives 5410 for the 100\,m towers and 30302 for the km shafts in case~1, at the adopted recoil speed. The centimeter-scale margin is sensitive to recoil speed, timing and finite pulse duration. For the ZAIGA horizontal launch geometry of Fig.~\ref{fig:detector-geometry}(b), the ideal one-loop example also needs approximately 12\,m longitudinal clearance beyond its 1\,km sampling separation and 4.9\,m of vertical clearance. These are geometric requirements for the drawn launch.

\begin{table}[htbp]
\centering\small
\begin{tabular*}{\linewidth}{@{\extracolsep{\fill}}lrrrrrrrr@{}}
\toprule
 & & & Case 1 & Case 2a &\multicolumn{4}{c}{Case 2b (multi-loop)}\\
\cmidrule(l){6-9}
Instrument and partner & $H_a$ & $T_a$ & $n_a^{(1)}$ & $\tau_a$ & $\tau_a$ & $Q_a$ & $f_{r,a}$ & $W_{\min}$\\
 & m & s & & s & s & & Hz & m\\
\midrule
100 m tower with tower &50&1.4&5411&$50/264$&0.155&9&3.226&48.462\\
100 m tower with AICE &50&1.4&5411&$50/264$&0.165&8&3.030&49.970\\
AICE with either tower &70&2.5&4242&$70/264$&0.165&15&3.030&69.734\\
\bottomrule
\end{tabular*}
\caption{Spatial limits and illustrative resonant settings for AION-100 and MAGIS-100 (the two towers) and AICE. We set $L_a=2H_a$, $\Delta z_a=H_a$, $g=9.81\,\mathrm{m\,s^{-2}}$ and $v_{\rm rec}=0.0066\,\mathrm{m\,s^{-1}}$ for the calculation. Cases 2a and 2b use $n_0=40000$. The last column gives the full extent in case 2b. No allowance is made for pulse duration or end clearances.}
\label{tab:vertical-settings}
\end{table}

\subsubsection*{Consequences for sensitivity and numerical benchmarks}
\begin{figure}[htbp]
\centering
\includegraphics[width=\textwidth]{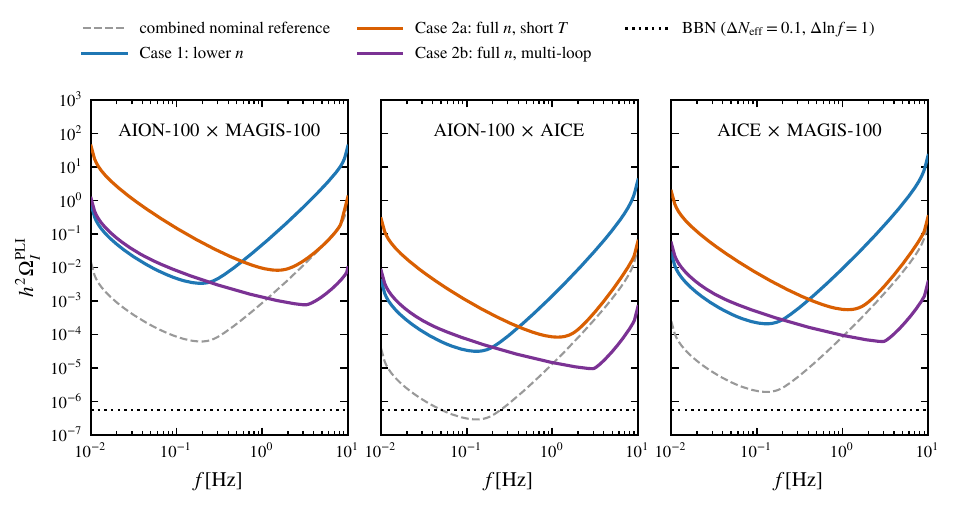}
\caption{Shot-noise-limited power-law-integrated (PLI) sensitivity to the intensity $h^2\Omega_I$ of an isotropic gravitational-wave background for the three pairs of vertical $100$~m-scale detectors. Each curve assumes $\mathrm{SNR}=1$ and one year of coincident data. The dashed gray curves use the nominal three-pulse sequence, which exceeds the available height. Blue curves retain $T_a$ and reduce $n_a$ (case~1). Orange and purple curves retain $n_a=4\times10^4$ and use a single short diamond (case~2a) or a fixed resonant sequence (case~2b), respectively, with the settings of \cref{tab:vertical-settings}. The minimum of each curve is the flat threshold listed in \cref{tab:ratio-sens}. All three pairs have $\gamma_V^{ab}=0$. The dotted line at $5.6\times10^{-7}$ illustrates the integrated radiation-density bound for the benchmark $\Delta N_{\rm eff}=0.1$ assuming a flat spectrum confined to $\Delta\ln f=1$. }
\label{fig:I_vertical}
\end{figure}

\begin{figure}[htbp]
\centering
\includegraphics[width=.86\textwidth,height=.60\textheight,keepaspectratio]{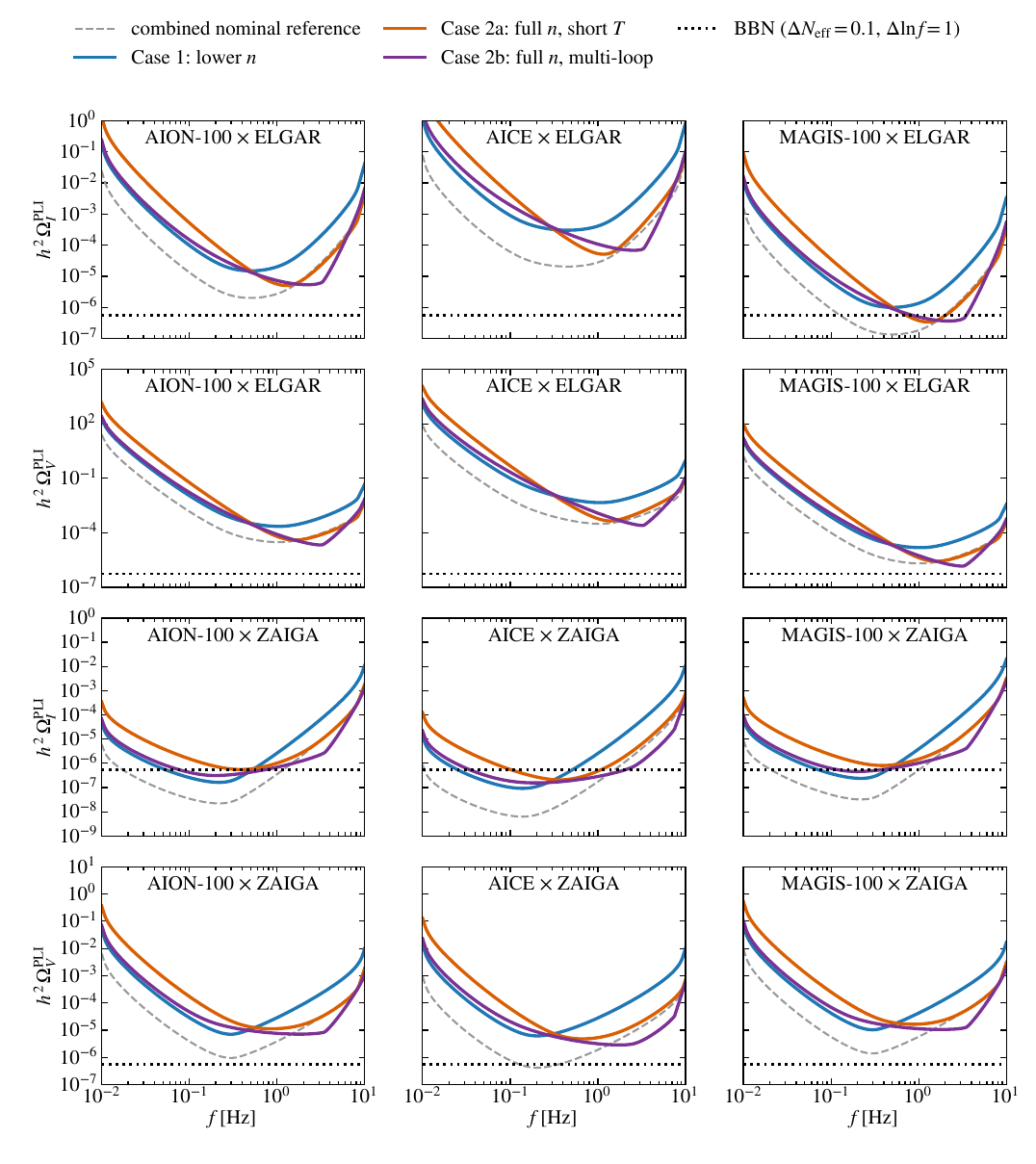}
\caption{Shot-noise-limited PLI sensitivity of vertical $100$~m-scale detectors paired with ELGAR (top two rows) or ZAIGA (bottom two rows). For each partner, the upper row shows $h^2\Omega_I$ assuming $V=0$ and the lower row shows $h^2|\Omega_V|$ assuming known intensity. The dashed gray curve is the combined nominal reference. The observing time, SNR, sequence colors and one-e-fold BBN reference follow Fig.~\ref{fig:I_vertical}. Only the vertical sequence changes within each panel. ELGAR uses a four-pulse sequence with separate benchmark orientations for $I$ and $V$. ZAIGA uses two orthonormal zero-sum arm combinations. In case~2b, the vertical resonance is fixed at $10/3$~Hz for ELGAR and at $3.5$~Hz (AION-100 or MAGIS-100) or $2.5$~Hz (AICE) for ZAIGA. The dotted level in the $V$ panels corresponds to maximal circular polarization, $|\Omega_V|=\Omega_I$.}
\label{fig:IV_horizontal}
\end{figure}

In the factorized response model, pulse timing changes the frequency weighting while leaving the angular response unchanged. For two radial axes on a spherical Earth the axes and the site separation lie in one plane. Reflection in this plane reverses the parity-odd integrand, giving $\gamma_V^{ab}=0$ for an isotropic background at every frequency. The three vertical pairs therefore constrain intensity alone. For case 1, \cref{eq:rescale-sens} gives $F_a=7.39$ for either tower with $\Delta z_{a,0}=50$~m and $F_a=14.68$ for AICE with $\Delta z_{a,0}=109$~m. At fixed phase noise the entire shot-noise PLI curve scales by $F_aF_b$ for two modified detectors. With one modified detector the factor is $F_a$ for either accessible Stokes component.
Figures~\ref{fig:I_vertical} and~\ref{fig:IV_horizontal} use the frequency-dependent overlap functions of Sec.~\ref{sec:earth}. We use a spherical Earth of radius $6371$~km and representative coordinates (latitude, east longitude in degrees) of $(54.55,-0.82)$ for AION-100, $(41.84,-88.26)$ for MAGIS-100, $(46.304,6.038)$ for AICE, $(43.94,5.48)$ for ELGAR and $(30.10,114.90)$ for ZAIGA. These choices matter particularly for AION-100--MAGIS-100, whose separation angle of $55.76^\circ$ lies close to a zero of the leading intensity overlap at $\cos^2\beta=1/3$.

We assume white differential phase-noise amplitudes of $10^{-5}\,\mathrm{rad}/\sqrt{\mathrm{Hz}}$ for AION-100 and AICE, and $\sqrt{2}\times10^{-5}\,\mathrm{rad}/\sqrt{\mathrm{Hz}}$ for MAGIS-100, whose quoted target is per source~\cite{MAGIS-100:2021etm}. We keep these amplitudes fixed as the pulse sequence changes. Each curve uses one fixed configuration over the full observing time. We neglect GGN, finite pulse duration, light transit time and atom loss in these two figures.

For $X=I,V$, the threshold for a power law with index $\alpha$ is
\begin{equation}
 A_{\alpha,X}^{-2}
 =2\tobs\left(\frac{3H_{100}^2}{2\pi^2}\right)^2
 \int_{\mathcal B}\mathrm{d}f\,\frac{|\gamma_X^{ab}(f)|^2}
 {f^6 r_a^2(f)r_b^2(f)}
 \left(\frac{f}{f_*}\right)^{2\alpha},
 \qquad H_{100}=\frac{H_0}{h}.
 \label{eq:flat-sens}
\end{equation}
Here $r_a$ and $r_b$ contain shot noise alone. We sample $-10\leq\alpha\leq10$ in steps of 0.125 and use 18\,001 logarithmically spaced frequencies on $\mathcal B=[0.01,10]$\,Hz. The pivot is computed from the continuum-slope tangent at $\alpha=0$. For the overlaps we expand the angular kernels through $\ell=4$ and evaluate their coefficients with 12 Gauss--Legendre nodes and 24 azimuths. The Rayleigh calculation uses 1536 propagation azimuths and the same array weights for both the signal and noise. The minimum of the PLI curve equals $A_{0,X}$. To see this, define $\ln(f_p/f_*)=\langle\ln(f/f_*)\rangle$, where the average uses the normalized integrand at $\alpha=0$. Jensen's inequality gives $\langle(f/f_p)^{2\alpha}\rangle\geq1$. Thus at $f_p$ every normalized power law lies at or below the flat threshold, which itself belongs to the envelope there. On the discrete slope grid the minimum can extend over a short frequency interval containing $f_p$.

For the vertical pairs, case~2b yields the lowest thresholds among the three modified sequences (Fig.~\ref{fig:I_vertical}). Relative to case~1 the improvement is a factor of $4.38$ for AION-100--MAGIS-100, $3.30$ for AION-100--AICE and $3.39$ for AICE--MAGIS-100. This ranking depends on usable bandwidth. Restricting the integral to $0.01$--$1$\,Hz gives $9.99\times10^{-5}$ for AION-100--AICE in case~2b and $3.16\times10^{-5}$ in case~1. Over the full band, even with the case~2b gain, all three minima remain above the nominal thresholds. The case~2b minima occur near $3$~Hz (\cref{tab:ratio-sens}), at frequencies that differ slightly from the individual resonances because the PLI threshold depends on the full pair response. At $f\tau_a\ll1$ the $Q_a$ diamonds of \cref{eq:sum-sens} also add coherently, so the case~2b curves lie below the case~2a curves at low frequency as well.

\begin{table}[htbp]
\centering\small
\begin{tabular*}{\linewidth}{@{\extracolsep{\fill}}lcrrrcccc@{}}
\toprule
 & Nominal &\multicolumn{3}{c}{Threshold relative to nominal}&\multicolumn{4}{c}{$f_p$ (Hz)}\\
\cmidrule(lr){3-5}\cmidrule(l){6-9}
Pair & $h^2\Omega_I$ & 1 & 2a & 2b & Nominal & 1 & 2a & 2b\\
\midrule
AION-100--MAGIS-100 &$6.19\times10^{-5}$&54.65&134.09&12.48&0.191&0.191&1.503&3.168\\
AION-100--AICE &$2.91\times10^{-7}$&108.54&287.58&32.89&0.130&0.130&1.151&2.934\\
AICE--MAGIS-100 &$1.93\times10^{-6}$&108.54&285.94&31.99&0.130&0.130&1.155&2.940\\
\bottomrule
\end{tabular*}
\caption{Nominal intensity PLI minima in Fig.~\ref{fig:I_vertical}, the ratios of the constrained minima to the nominal minimum for each pair, and the corresponding continuum-slope pivot frequencies $f_p$. The settings are given in \cref{tab:vertical-settings}.}
\label{tab:ratio-sens}
\end{table}

For pairs with a horizontal detector, recall the separation parameter $\xi$ of \cref{eq:small-sep-parameter}. For a flat energy-density spectrum, the strain power spectrum scales as $f^{-3}$. In the limit $\xi\ll1$, if the constant term of $\gamma_I^{ab}$ and the linear term of $\gamma_V^{ab}$ are nonzero, the separate contributions scale as
\begin{equation}
 \frac{\mathrm{d}\,\mathrm{SNR}_I^2}{\mathrm{d}f}
 \propto\frac{f^{-6}}{r_a^2(f)r_b^2(f)},\qquad
 \frac{\mathrm{d}\,\mathrm{SNR}_V^2}{\mathrm{d}f}
 \propto\frac{f^{-4}}{r_a^2(f)r_b^2(f)}.
 \label{eq:weight-sens}
\end{equation}
The extra factor of $f^2$ gives higher frequencies greater relative weight in the polarization search. A horizontal partner permits a nonzero $\gamma_V^{ab}$ only for suitable orientations. At a geometric zero of either leading coefficient the corresponding scaling must be reconsidered. For ELGAR with $T=0.2$~s the first two four-pulse response maxima occur at $1/(3T)=1.67$~Hz and $2/(3T)=3.33$~Hz, with a null at $1/(2T)=2.50$~Hz. At full momentum transfer, recoil alone requires $f_{r,a}\geq n_0 v_{\rm rec}/(2H_a)$, giving $2.64$~Hz for either tower and $1.89$~Hz for AICE. Neither can align its fundamental with the first ELGAR maximum in this geometry. Both can reach the vicinity of the second, subject to the full trajectory and duration constraints. The preferred setting for ELGAR or ZAIGA depends on the frequency integral for the chosen observable, including the partner's response and the overlap function.

For ELGAR we difference two perpendicular arm averages, each formed from 80 gradiometers with independent endpoint noises of $10^{-6}\,\mathrm{rad}/\sqrt{\mathrm{Hz}}$. The resulting difference has phase-noise amplitude $2\times10^{-6}/\sqrt{80}\,\mathrm{rad}/\sqrt{\mathrm{Hz}}$~\cite{Canuel:2019abg}. We take the first arm at $0^\circ$ for $I$ and $45^\circ$ for $V$, measured from the great-circle direction toward the partner. These are separate orientation benchmarks. For ZAIGA we use two orthonormal zero-sum combinations of the three calibrated arm readouts. With a vertical partner, the intensity and circular-polarization overlap vectors are orthogonal in this subspace (Appendix~\ref{app:triangle}). We combine the two overlaps in quadrature for each Stokes component, assuming equal, independent differential atom shot noise of $10^{-7}\,\mathrm{rad}/\sqrt{\mathrm{Hz}}$ per arm. We use $(L,n,T)=(16.3\,\mathrm{km},1000,0.2\,\mathrm{s})$ for ELGAR and $(1\,\mathrm{km},2000,1\,\mathrm{s})$ for ZAIGA, with $k=2\pi/(780\,\mathrm{nm})$.
For case~2b we align the vertical resonance with an accessible maximum of the horizontal response and choose the largest $Q_a$ at that frequency consistent with the height and duration limits. With ELGAR we use $\tau_a=0.15$~s and $Q_a=9$ for either tower or $16$ for AICE. With ZAIGA we use $(\tau_a,Q_a)=(1/7\,\mathrm{s},9)$ for either tower and $(1/5\,\mathrm{s},10)$ for AICE. The same timing is used for both observables. These are illustrative fixed settings. Among the modified sequences in Fig.~\ref{fig:IV_horizontal}, case~2a gives the lowest intensity thresholds with ELGAR, while case~2b gives the lowest circular-polarization thresholds. With ZAIGA, case~1 gives the lowest intensity thresholds. For circular polarization, case~2b improves the AICE--ZAIGA threshold by a factor of $2.14$ relative to case~1. The corresponding thresholds for the other two ZAIGA pairs differ by less than $3\%$ between cases~1 and~2b.

\subsubsection*{Nominal 100~m configurations}
\begin{figure}[htbp]
\centering
\includegraphics[width=\textwidth]{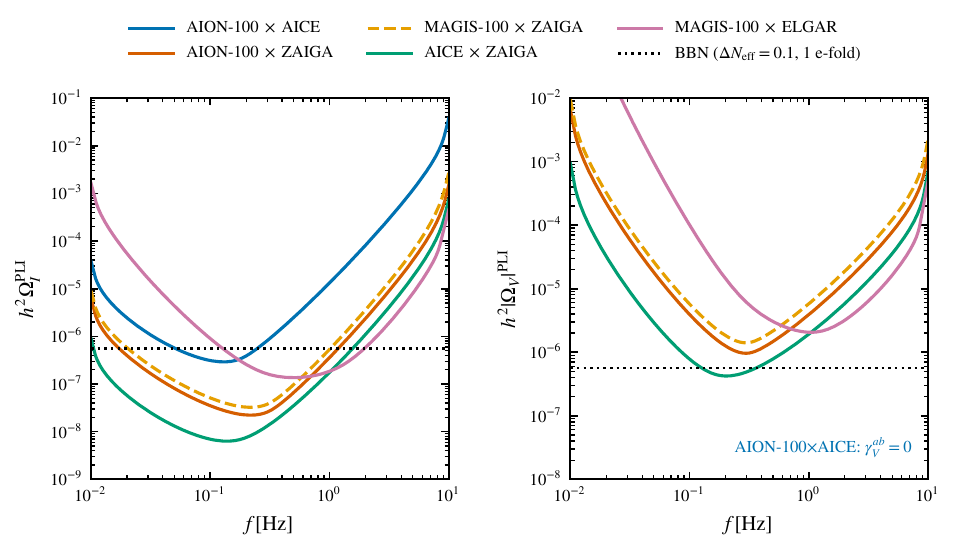}
\caption{Nominal shot-noise PLI curves for the five pairs with at least one component below the one-e-fold reference. The pink curve is ELGAR--MAGIS-100, with minima $h^2\Omega_I=1.36\times10^{-7}$ and $h^2|\Omega_V|=2.06\times10^{-6}$. The left panel gives $h^2\Omega_I$ and the right gives $h^2|\Omega_V|$ for the four pairs with nonzero $V$ response; the radial pair AION-100--AICE has $\gamma_V^{ab}=0$. The figure compares combined reference parameters before imposing shaft constraints. The dotted line assumes $\Delta N_{\rm eff}=0.1$ and $\Delta\ln f=1$; in the right panel it corresponds to $|\Omega_V|=\Omega_I$. The observing assumptions follow Fig.~\ref{fig:I_vertical}.}
\label{fig:IV_100m_nominal}
\end{figure}

Figure~\ref{fig:IV_100m_nominal} includes all pairs from Figs.~\ref{fig:I_vertical} and~\ref{fig:IV_horizontal} for which at least one nominal component lies below the one-e-fold reference. In intensity these are AION-100--AICE, the three ZAIGA pairs and ELGAR--MAGIS-100. For the latter pair the nominal intensity threshold is $1.36\times10^{-7}$, compared with $3.41\times10^{-7}$ and $3.67\times10^{-7}$ in cases~2a and~2b. For nominal AICE--ZAIGA, the intensity minimum is $6.30\times10^{-9}$ in both figures. Only nominal AICE--ZAIGA crosses the reference in $V$, at $4.22\times10^{-7}$. With shaft constraints, the three ZAIGA case~1 intensity thresholds are $1.64\times10^{-7}$ (AION-100), $2.39\times10^{-7}$ (MAGIS-100) and $9.25\times10^{-8}$ (AICE). The lowest vertical-pair intensity threshold among the constrained settings is $9.56\times10^{-6}$ for AION-100--AICE. The comparison depends on spectral support. For AION-100--ZAIGA in case~2a the full-band flat intensity threshold is $5.57\times10^{-7}$, whereas a flat signal confined to its most sensitive single e-fold gives $6.49\times10^{-7}$. The best constrained $V$ example with a 100\,m detector is ELGAR--MAGIS-100 in case~2b, about $1.47\times10^{-6}$.

% Floats may continue onto the next subsection if needed.

\subsection{Sensitivity of km-scale detectors}
\label{sec:vertical-km}

Moving towards kilometer-scale atom interferometry opens
new possibilities for probing both the intensity and
chirality of the cosmological GW background. 
We compare the six pairs formed by AION-km (Boulby, $54.55^\circ,-0.82^\circ$), MAGIS-km (SURF, $44.35^\circ,-103.75^\circ$), ZAIGA and ELGAR~\cite{Badurina:2019hst,MAGIS-100:2021etm,Canuel:2019abg,Zhan:2019quq}. The nominal km combination $D_0=2$\,km, $n_0=40000$ and $T=5$\,s requires $D_0+W_{\min}=3.32$\,km. This nominal configuration is used for the plotted km-scale responses. For the shaft-constrained comparison, we use case 1 with \(D=H=1\) km and \(n=30303\). Both km instruments initially have white differential ASD $3\times10^{-6}\,{\rm rad}/\sqrt{\rm Hz}$ to compare geometry at equal noise. We then vary the MAGIS-km noise and the single-link light time independently. The two horizontal arrays retain the settings of Sec.~\ref{sec:vertical-100}. We organize the following analysis around three distinct geometrical configurations: vertical--vertical, vertical--horizontal and horizontal--horizontal pairs, each offering complementary insight into the observational potential of terrestrial atom-interferometer networks.

\subsubsection*{The vertical--vertical pair}
AION-km--MAGIS-km has zero isotropic $V$ response. Its separation is $61.53^\circ$ and the magnitude of its low-frequency intensity overlap is 0.042, or 16\% of the coincident parallel value. With common km noise, in the shaft-constrained comparison the shot-noise-limited intensity threshold is $1.13\times10^{-10}$ at $f_p=0.054$\,Hz. If the alternative MAGIS-km target is $10^{-5}\,{\rm rad}/\sqrt{\rm Hz}$ per endpoint, its differential ASD becomes $\sqrt{2}\times10^{-5}$. All shot-noise-limited thresholds involving MAGIS-km worsen by a factor 4.71. The vertical-pair threshold becomes $5.30\times10^{-10}$, and ZAIGA--AION-km then has the lowest intensity threshold of these six pairs.

\subsubsection*{The vertical–horizontal pair}
A horizontal partner gives access to both Stokes components. For a radial axis paired with ELGAR, let $\psi$ be the angle between ELGAR's first arm and the great circle toward the partner. For $\xi\ll1$ the overlaps of the radial axis with ELGAR's arm difference reduce to
\begin{equation}
 \gamma_I^{ab}\simeq\frac{2}{5}\sin^2\!\beta\,\cos2\psi,
 \qquad
 |\gamma_V^{ab}|\simeq\frac{4}{15}\,\frac{2\pi fR_\oplus}{c}\,\sin^2\!\beta\,|\sin2\psi| ,
 \label{eq:km-leading}
\end{equation}
where $R_\oplus$ is the Earth radius. The azimuths $\psi=0$ and $\psi=\pi/4$ maximize the respective leading magnitudes. Their ratio is
\begin{equation}
 \frac{\max_\psi|\gamma_V^{ab}|}{\max_\psi|\gamma_I^{ab}|}\simeq\frac{2}{3}\,\frac{2\pi f R_\oplus}{c}
 \simeq0.089\left(\frac{f}{1\,\mathrm{Hz}}\right),
 \label{eq:km-ratio}
\end{equation}
for $\sin\beta\ne0$. This compares separately optimized responses. At a fixed angle the leading ELGAR ratio also contains $|\tan 2\psi|$ when the intensity overlap is nonzero. Both absolute overlaps vanish as $\sin^2\beta$ for neighboring sites. This geometrical suppression accounts for the difference between ELGAR--AION-km and ELGAR--MAGIS-km. For a vertical partner the normalized ZAIGA zero-sum norms carry the same factor $\sqrt{3/8}$ relative to the independently optimized ELGAR overlaps.
Table~\ref{tab:km-sens} gives the thresholds and their logarithmically weighted pivot frequencies. The shot-noise-limited ZAIGA--MAGIS-km and ZAIGA--AION-km polarization thresholds are close because both pairs have $\sin^2\beta$ near unity.

\subsubsection*{The horizontal--horizontal pair}

The ZAIGA--ELGAR pair provides a complementary configuration in which both
instruments have horizontal baselines. Its sensitivity is independent of
the shaft and vertical-link assumptions. For the adopted horizontal-array
parameters, its shot-noise-limited thresholds are $h^2\Omega_I=1.41\times10^{-9}$ and
$h^2|\Omega_V|=2.95\times10^{-8}$ (Table~\ref{tab:km-sens}).
With unmitigated NLNM Rayleigh gravity-gradient noise, this pair achieves
the best intensity sensitivity among the six configurations,
$h^2\Omega_I=3.41\times10^{-9}$, while remaining highly competitive
for circular polarization, with $h^2|\Omega_V|=3.74\times10^{-8}$
(Table~\ref{tab:scen}).

A one-year unit-SNR forecast and a credible upper limit from observations answer different statistical questions. For example, the LIGO--Virgo--KAGRA limit for a flat spectrum, $\Omega_{\rm GW}\leq2.8\times10^{-9}$ at 25\,Hz, is a 95\% credible upper bound derived from data~\cite{Virgo:2025aai}, whereas the thresholds quoted here are expected unit-SNR sensitivities.

\begin{figure}[htbp]
\centering
\includegraphics[width=\textwidth]{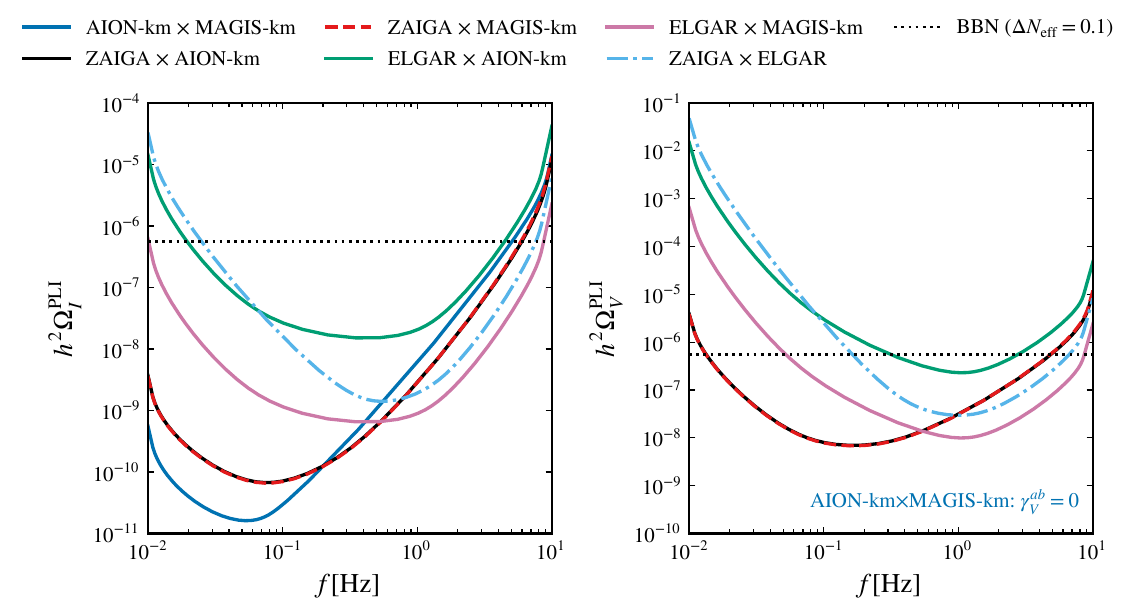}
\caption{Shot-noise PLI sensitivities for the six km-scale detector pairs. The primary comparison assumes a common phase-noise level for the km-scale detectors, zero optical delay, one year of coincident observation, and unit SNR. The ELGAR orientation depends on the background component and the partner detector. The radial pair contributes only to the intensity panel. Table~\ref{tab:km-sens} lists separate values for the nearly coincident ZAIGA curves in the shaft-constrained configuration.}
\label{fig:IV_km}
\end{figure}

\begin{table}[htbp]
\centering{
\scriptsize
\begin{tabular}{lr rrr rrr}\toprule
&&\multicolumn{3}{c}{Intensity}&\multicolumn{3}{c}{Circular polarization}\\
\cmidrule(lr){3-5}\cmidrule(l){6-8}
Pair & $\beta$ (deg)&$A_0$&$f_p$ (Hz)&$A_{0,\rm delay}$&$A_0$&$f_p$ (Hz)&$A_{0,\rm delay}$\\\midrule
% BEGIN generated km
AION-km--MAGIS-km & 61.53 & $1.13\times10^{-10}$ & 0.054 & $1.15\times10^{-10}$ & --- & --- & --- \\
ZAIGA--AION-km & 79.00 & $1.78\times10^{-10}$ & 0.077 & $1.79\times10^{-10}$ & $1.84\times10^{-8}$ & 0.167 & $1.84\times10^{-8}$ \\
ZAIGA--MAGIS-km & 97.62 & $1.74\times10^{-10}$ & 0.077 & $1.75\times10^{-10}$ & $1.80\times10^{-8}$ & 0.167 & $1.81\times10^{-8}$ \\
ELGAR--AION-km & 11.37 & $4.00\times10^{-8}$ & 0.425 & $4.10\times10^{-8}$ & $6.05\times10^{-7}$ & 1.060 & $6.54\times10^{-7}$ \\
ELGAR--MAGIS-km & 71.61 & $1.73\times10^{-9}$ & 0.423 & $1.77\times10^{-9}$ & $2.62\times10^{-8}$ & 1.056 & $2.83\times10^{-8}$ \\
ZAIGA--ELGAR & 81.90 & $1.41\times10^{-9}$ & 0.548 & $1.41\times10^{-9}$ & $2.95\times10^{-8}$ & 1.009 & $2.95\times10^{-8}$ \\
% END generated km
\bottomrule\end{tabular}
}
\caption{Shot-noise thresholds $A_0$ and pivots for the six detector pairs at zero transit time for the shaft-constrained configurations. The adjacent columns give the flat thresholds when the illustrative single-link delay $t_\ell=D/c$ is retained for each vertical instrument. Each instrument retains its adopted phase ASD in both delay calculations. The two km vertical detectors share the same differential ASD. The delay changes the frequency weights and cannot in general be represented by the constant factor in \cref{eq:rescale-sens}. ZAIGA entries use the two zero-sum channels defined in Appendix~\ref{app:triangle}.}
\label{tab:km-sens}
\end{table}

\begin{table}[htbp]
\centering
{
\small
\begin{tabular}{lrrrr}\toprule
&\multicolumn{2}{c}{Shot noise}&\multicolumn{2}{c}{Shot noise + NLNM Rayleigh GGN}\\
\cmidrule(lr){2-3}\cmidrule(l){4-5}
Pair & $h^2\Omega_I$ & $h^2|\Omega_V|$ & $h^2\Omega_I$ & $h^2|\Omega_V|$\\\midrule
% BEGIN generated summary
AION-km--MAGIS-km & $1.13\times10^{-10}$ & --- & $3.11\times10^{-7}$ & --- \\
ZAIGA--AION-km & $1.78\times10^{-10}$ & $1.84\times10^{-8}$ & $4.66\times10^{-8}$ & $3.50\times10^{-7}$ \\
ZAIGA--MAGIS-km & $1.74\times10^{-10}$ & $1.80\times10^{-8}$ & $4.58\times10^{-8}$ & $3.44\times10^{-7}$ \\
ELGAR--AION-km & $4.00\times10^{-8}{}^{\dagger}$ & $6.05\times10^{-7}{}^{\dagger}$ & $9.79\times10^{-8}$ & $8.15\times10^{-7}$ \\
ELGAR--MAGIS-km & $1.73\times10^{-9}$ & $2.62\times10^{-8}$ & $4.25\times10^{-9}$ & $3.54\times10^{-8}$ \\
ZAIGA--ELGAR & $1.41\times10^{-9}$ & $2.95\times10^{-8}$ & $3.41\times10^{-9}$ & $3.74\times10^{-8}$ \\
\midrule
AICE--AION-km & $1.81\times10^{-8}$ & --- & $1.88\times10^{-5}$ & --- \\
AICE--MAGIS-km & $5.31\times10^{-8}{}^{\dagger}$ & --- & $5.50\times10^{-5}$ & --- \\
AICE--AION-100 & $3.16\times10^{-5}$ & --- & $6.72\times10^{-4}$ & --- \\
ZAIGA--AION-100 & $1.64\times10^{-7}$ & $7.12\times10^{-6}{}^{\dagger}$ & $2.06\times10^{-5}$ & $1.66\times10^{-4}$ \\
ZAIGA--MAGIS-100 & $2.39\times10^{-7}$ & $1.04\times10^{-5}{}^{\dagger}$ & $2.97\times10^{-5}$ & $2.44\times10^{-4}$ \\
ELGAR--AICE & $3.02\times10^{-4}{}^{\dagger}$ & $4.57\times10^{-3}{}^{\dagger}$ & $3.97\times10^{-4}$ & $4.67\times10^{-3}$ \\
ELGAR--MAGIS-100 & $1.01\times10^{-6}$ & $1.52\times10^{-5}{}^{\dagger}$ & $1.45\times10^{-6}$ & $1.61\times10^{-5}$ \\
% END generated summary
\bottomrule\end{tabular}
}
\caption{Flat-spectrum amplitudes at the minima of the one-year PLI curves. The vertical instruments use case~1 with $D=L/2$, the largest permitted integer $n$ at fixed $\tau$. All entries assume zero transit time. Each entry assumes the quoted phase ASD, unit SNR and zero environmental cross-spectrum. The $I$ column sets $V=0$ and the $V$ column treats the intensity contribution to the mean as known. A dash indicates an exact radial-pair null. A dagger marks shot-noise entries above the amplitude at which a flat background would equal the shot noise of one of the two readouts at its most sensitive frequency, about $3.5\times10^{-8}$ for a km-scale vertical readout, $1.1\times10^{-6}$ for ELGAR and $1.3\times10^{-6}$ for ZAIGA. These entries are null-signal sensitivities outside the weak-signal regime (Sec.~\ref{sec:ggn}). The criterion is applied to the shot-noise columns only. Each ELGAR entry uses the component-specific orientation relative to that partner. Independent installations or reorientation would be required to realize different bearings. Table~\ref{tab:km-sens} gives the shot-noise pivots for the six km-scale pairs. ZAIGA entries use the two zero-sum channels defined in Appendix~\ref{app:triangle}.}
\label{tab:scen}
\end{table}

Table~\ref{tab:scen} evaluates shot noise and unmitigated NLNM Rayleigh noise with the same array weights, spatial settings and frequency integral. With unmitigated Rayleigh noise, the lowest intensity threshold is $3.41\times10^{-9}$ for ZAIGA--ELGAR. For polarization, ELGAR--MAGIS-km gives $3.54\times10^{-8}$, close to the $3.74\times10^{-8}$ of ZAIGA--ELGAR. With $t_\ell=D/c$ for the vertical link, the ELGAR--MAGIS-km value becomes $3.94\times10^{-8}$, reversing this close ranking. Using the nominal 2\,km separation in the same delay model gives $5.11\times10^{-8}$ for ELGAR--MAGIS-km. The fixed-endpoint approximation also matters here: for a km fountain $k_R W\simeq2.1$ at 1\,Hz, close to the shot-noise-only polarization pivot. Acceleration can vary appreciably along the trajectories on this scale. ELGAR--AION-km lies above the one-e-fold reference for $V$ even with shot noise alone. For a residual seismic ASD fraction $\epsilon_a(f)$, use $r_a^2=(r_a^{\rm shot})^2+\epsilon_a^2(r_a^{\rm GGN})^2$ in \cref{eq:flat-sens}. A local subtraction requirement must be calculated from an assumed residual spectrum because mitigation changes the frequency weights and the pivot. Site and array measurements would be needed to validate that residual~\cite{Junca:2019xvh,Badurina:2022ngn}.

% Floats may continue onto the next subsection if needed.

\section{Conclusions}\label{sec:conclusions}

In this work, we investigated how different pairings of
terrestrial atom interferometers can probe the intensity
and chirality of the cosmological gravitational-wave
background.
\Cref{fig:map} presents the large-scale atom-interferometer
experiments and candidate sites considered in this study,
with their configurations and benchmark parameters
summarized in \cref{tab:detector-benchmarks}.
%We identified how terrestrial atom-interferometer pairs can measure the intensity and isotropic circular polarization of the stochastic gravitational-wave background and assessed whether they can probe cosmologically interesting amplitudes. 
On a spherical Earth, two radial baselines lie in the same plane as the line joining their sites, so their parity-odd Stokes \(V\) overlap vanishes at all frequencies.  A horizontal baseline can break this reflection symmetry. At wavelengths much longer than the site separation, the leading intensity overlap depends only on the angle between the baselines, while the circular-polarization overlap grows linearly with frequency for pairs sensitive to it. For a horizontal--vertical pair, the leading \(|\gamma_V^{ab}|\) is largest for sites separated by \(90^\circ\) with the horizontal baseline at \(45^\circ\) to the great circle. For two horizontal baselines, the optimum occurs at antipodal sites and can be twice as large (\cref{fig:pair-baselines,fig:geometry} and \cref{tab:optimal-baseline-orientations}). A single cross-spectrum measures the combination \(\gamma_I^{ab}I+\gamma_V^{ab}V\). With a vertical partner, ZAIGA's two calibrated zero-sum arm combinations provide independent intensity and polarization responses in the symmetric noise model. For ELGAR, the responses to the two observables are maximized by separate layouts whose bearings differ by \(45^\circ\).

We compute the threshold for each Stokes component separately in the weak-signal limit, using one year of coincident observations and \(\mathrm{SNR}=1\). At the 100~m scale, the available shaft height materially changes the results (\crefrange{fig:I_vertical}{fig:IV_100m_nominal} and \cref{tab:vertical-settings,tab:ratio-sens}). The ensemble separation and the entire fountain trajectory must fit in the same shaft, \(\Delta z_a+W_a\leq L_a\), while the wave-packet separation itself grows as \(n_a v_{\rm rec}\tau_a\). Among pairs with a 100 m-class vertical detector, AICE--ZAIGA has the lowest shot-noise-limited thresholds for both intensity and circular polarization at the nominal detector parameters, with \(h^2\Omega_I=6.30\times10^{-9}\) and \(h^2|\Omega_V|=4.22\times10^{-7}\). AICE–ZAIGA is also the only pair in this comparison whose circular-polarization threshold falls below the cosmological reference of \(5.6\times10^{-7}\). This reference follows from the integrated radiation-density bound for \(\Delta N_{\rm eff}=0.1\) and a flat spectrum spanning one e-fold. The nominal vertical trajectories exceed the available height. Reducing momentum transfer at fixed interrogation time preserves the frequency dependence, while shorter, high-momentum-transfer sequences shift the response to higher frequencies, where repeated loops can recover sensitivity in a narrower band. All three ZAIGA pairs retain sub-reference intensity thresholds in the fixed-time case, with AICE--ZAIGA reaching \(9.25\times10^{-8}\). The best constrained vertical-only pair, AION-100--AICE, reaches \(9.56\times10^{-6}\). For polarization, the best constrained example is the resonantly operated MAGIS-100 paired with ELGAR at \(1.47\times10^{-6}\), above the one-e-fold reference.

At kilometer scales, the nominal shot-noise curves in \cref{fig:IV_km} favour AION-km--MAGIS-km for intensity, at \(h^2\Omega_I\simeq1.6\times10^{-11}\), and ZAIGA paired with either vertical instrument for polarization, at \(h^2|\Omega_V|\simeq7\times10^{-9}\). The nominal vertical configuration requires 3.32~km of shaft. With the shaft-constrained settings, equal differential phase noise for the two vertical instruments and zero optical delay, the corresponding thresholds are \(1.13\times10^{-10}\) for intensity and \(1.80\)--\(1.84\times10^{-8}\) for polarization, with pivot frequencies of \(0.054\) and \(0.167\)~Hz, respectively (\cref{tab:km-sens}). The two ZAIGA pairs have nearly equal reach in both Stokes components because both site separations are close to the geometric optimum.

Gravity-gradient noise (GGN) changes which pairs are most sensitive. The cross-correlation variance depends on the product of the two strain-noise power spectra, so independent seismic noise at either site can reduce the reach even when the mean environmental cross-spectrum vanishes. The single-readout and pair noise spectra show how Rayleigh-wave coupling, depth, array averaging and the nulls of the fixed pulse sequences determine the frequencies that would carry the measurement (\cref{fig:budget-pairs,fig:budget-single,fig:budget-pairs-ext} and \cref{tab:noise-budget}). With unmitigated Rayleigh GGN evaluated using Peterson's New Low-Noise Model, ZAIGA--ELGAR gives the lowest intensity threshold, \(3.41\times10^{-9}\). For polarization, ELGAR--MAGIS-km and ZAIGA--ELGAR reach \(3.54\times10^{-8}\) and \(3.74\times10^{-8}\), respectively (\cref{tab:scen}). Including the illustrative vertical-link delay moves ELGAR--MAGIS-km to \(3.94\times10^{-8}\), reversing this close ordering. Atmospheric and body-wave GGN and residual technical noise, including laser-frequency noise, are outside this numerical budget. Environmental correlations between sites can also bias the inferred background. The coherence estimates in \cref{fig:ggn-corr} motivate coincident seismic measurements, particularly for nearby sites, to establish that bias and quantify the residual after subtraction.

Taken together, these results identify a concrete opportunity for terrestrial atom interferometry. A vertical pair can provide the deepest shot-noise reach in total intensity, while a suitably oriented horizontal array gives the network access to primordial handedness. Several kilometer-scale pairs retain polarization sensitivity below the one-e-fold cosmological reference even in the low-noise Rayleigh model. Establishing the reach for a particular early-Universe source will require its spectrum over its full frequency support, together with measured environmental covariances and a demonstrated pulse sequence and duty cycle at each site. The same geometric criterion can guide extensions to space-based atom-interferometer networks, where the relative orientations and separations can vary during the observation.

\section*{Acknowledgements}

We thank Oliver Buchmueller and John Ellis for stimulating
discussions on the detection of gravitational waves with
cold-atom interferometers. A.~M.\ is particularly grateful
to the CERN Theory Department for its warm hospitality
during the visit in which these discussions inspired
the present work. A.~M.\ was supported by the Royal
Society through a University Research Fellowship
(Grant No.~URF\textbackslash R1\textbackslash 231782). The work of S.~S. and D.~K. was supported in part by the U.S. Department of Energy, Office of Science, National Quantum Information Science Research Centers, Co-design Center for Quantum Advantage (C2QA) under Contract No. DE-SC0012704. The work of D.~K. was also supported in part by the U.S. Department of Energy, Office of Science, Office of Nuclear Physics under Contracts No. DE-SC0026415 and No. DE-FG02-88ER40388.

AI-assisted tools (Claude and ChatGPT) were employed in the
development of numerical codes for computing the sensitivity
curves. All numerical results were independently verified by
the authors. The theoretical framework, physical insights,
and interpretation of the results are the authors' own.

\appendix
\section{Effective overlaps for ELGAR and ZAIGA}\label{app:networks}

The overlap functions derived in Section~\ref{sec:earth} describe
the cross-correlation between individual terrestrial baselines.
For multi-arm detectors such as ELGAR and ZAIGA, however, the
observable is constructed from a combination of arm readouts.
Our aim here is to identify the combinations that maximize
the cross-correlation SNR for a given Stokes component and
the geometries that allow the two components to be isolated,
following the approach of Seto and Taruya~\cite{Seto:2008sr}.
Where the detector orientation is a free parameter, we also
determine the optimal azimuth of the horizontal arms. For ELGAR, we adopt the difference of the two arm averages
to suppress common laser frequency noise~\cite{Canuel:2019abg},
while for ZAIGA we exploit its triangular geometry to construct
independent analysis channels. We derive the effective overlaps
and noise spectra for ELGAR and ZAIGA paired with vertical
interferometers in Appendices~\ref{app:elgar} and~\ref{app:triangle},
respectively, before turning to the ELGAR--ZAIGA pair in
Appendix~\ref{app:elgar-zaiga}.

\subsection{ELGAR paired with a vertical detector}\label{app:elgar}

ELGAR averages the differential phases of the $N=80$ gradiometers in
each of its two perpendicular arms. Each gradiometer has a baseline of $16.3$~km, and the full arm spans
$L_{\rm T}=32.1$~km~\cite{Canuel:2019abg}. Frequency fluctuations of the
interrogation laser enter both arm averages with the same response
and cancel when one average is subtracted from the
other~\cite{Canuel:2019abg}. Let $\Delta\phi_{j,m}(f)$
denote the differential phase of gradiometer $m$ in arm $E_j$, and
let $\mathcal T_E(f)$ be the phase transfer function of one ELGAR gradiometer.
The calibrated readout of the array is
\begin{equation}
  d_E(f)=\frac{1}{N\mathcal T_E(f)}\sum_{m=1}^N
  \left[\Delta\phi_{1,m}(f)-\Delta\phi_{2,m}(f)\right].
  \label{eq:app-elgar-readout}
\end{equation}
Throughout this appendix, we use calibrated gradiometer readouts
$d_a=\Delta\phi_a/\mathcal{T}_a(f)$ wherever the transfer function is nonzero. Its GW contribution is $s_a/\mathcal{T}_a(f)$. With this convention, the GW cross-spectrum
in \cref{eq:C} becomes, with $\widehat\gamma=(15/4)\gamma$,
\begin{equation}
  C^{\rm GW}_{ab,\mathrm{cal}}
  =\frac{4}{15}\left(\widehat\gamma_I^{ab}I+\widehat\gamma_V^{ab}V\right).
  \label{eq:app-single-correlation}
\end{equation}
We retain the GW propagation phase between sites and neglect its
variation across each array. All gradiometers in a given ELGAR arm
then have the same GW overlap with a distant vertical detector $v$,
so averaging preserves the single-gradiometer overlap. By linearity
of the cross-spectrum, the overlap of the ELGAR readout is
\begin{equation}
  \widehat\gamma_X^{Ev}(f)=\widehat\gamma_X^{\rm h\text{-}v}(f,\psi)
                   -\widehat\gamma_X^{\rm h\text{-}v}(f,\psi+\pi/2),
  \qquad X=I,V,
  \label{eq:app-elgar-overlap}
\end{equation}
where $\widehat\gamma_X^{\rm h\text{-}v}$ is the single horizontal--vertical overlap
and $\psi$ is the azimuth of the first arm relative to the great
circle toward $v$.

At low frequency, the horizontal--vertical overlaps of
Sec.~\ref{sec:earth} give
\begin{align}
  \widehat\gamma_I^{Ev}
  &\simeq P_2(\sin\beta\cos\psi)-P_2(\sin\beta\sin\psi)
   =\frac32\sin^2\beta\cos 2\psi, \nonumber\\
  |\widehat\gamma_V^{Ev}|
  &\simeq\frac{2\pi fR_\oplus}{c}\sin^2\beta\,|\sin 2\psi|,
  \label{eq:app-elgar-vertical}
\end{align}
where $\beta$ is the geocentric site separation. The magnitude of the intensity overlap is maximal at
$\psi=0^\circ$, where the circular-polarization overlap vanishes.
At $\psi=45^\circ$, the magnitude of the circular-polarization
overlap is maximal and the intensity overlap vanishes.

To evaluate the cross-correlation SNR, we need the noise PSD $P_E$
of the calibrated ELGAR arm difference in \cref{eq:app-elgar-readout}.
This PSD receives contributions both from the noise spectra of the
individual arms as well as from the cross-spectrum resulting from correlations of the noise
between the arms. Let $P^E_{ij}$ denote the noise cross-spectrum of
the calibrated averages of arms $E_i$ and $E_j$. Then
\begin{equation}
  P_E=P^E_{11}+P^E_{22}-2\operatorname{Re}P^E_{12}.
  \label{eq:app-elgar-noise}
\end{equation}
Here $P^E_{11}$ and $P^E_{22}$ are the noise PSDs of the calibrated
averages of arms $E_1$ and $E_2$, respectively, and $P^E_{12}$ is the
noise cross-spectrum between those averages.

Shot noise is independent between gradiometers, so its contribution
to $P^E_{12}$ vanishes. Within each arm, only the $N$ gradiometer
auto-spectra contribute to the power of the average, giving
$P^{E,\mathrm{shot}}_{ii}=\delta\phi_E^2/(N|\mathcal T_E|^2)$, where
$\delta\phi_E$ is the differential phase-noise ASD of one gradiometer.
The two arm PSDs therefore add in \cref{eq:app-elgar-noise},
\begin{equation}
  P_E^{\mathrm{shot}}=\frac{2\delta\phi_E^2}{N|\mathcal T_E|^2}.
  \label{eq:app-elgar-shot}
\end{equation}
For Rayleigh-wave GGN, the cross-spectra in \cref{eq:Pij} enter
both the power of each arm average and the cross term between the arms.
We include these contributions by averaging the gradiometer responses
within each arm, subtracting the two averages, and then averaging the
squared magnitude of the difference over wave directions.

\subsection{ZAIGA paired with a vertical detector}\label{app:triangle}

From the three calibrated ZAIGA arm readouts we form the orthonormal combinations $(d_1-d_2)/\sqrt{2}$ and $(d_1+d_2-2d_3)/\sqrt{6}$. Both are orthogonal to the symmetric channel $d_\Sigma=(d_1+d_2+d_3)/\sqrt{3}$. A noise contribution cancels in both combinations if it enters all three calibrated arms with the same complex transfer function. A laser fluctuation shared by only two arms can cancel in their difference while remaining in the other channel. In the forecast we use the laser-noise assumption of Sec.~\ref{sec:ggn} and apply the zero-sum projection to select the GW responses derived below. Write $\boldsymbol g_X=(\widehat\gamma_X^{1v},\widehat\gamma_X^{2v},\widehat\gamma_X^{3v})^T$ and $\boldsymbol P=\mathsf{Id}_3-\boldsymbol u\boldsymbol u^T/3$ with $\boldsymbol u=(1,1,1)^T$. A unit weight vector $\boldsymbol w$ with $\boldsymbol u^T\boldsymbol w=0$ gives a normalized overlap $\boldsymbol w^T\boldsymbol g_X$. Its maximal magnitude is
\be
\widehat\gamma_{X,\mathrm{eff}}=\|\boldsymbol P\boldsymbol g_X\|,\qquad
\boldsymbol w_X=\boldsymbol P\boldsymbol g_X/\|\boldsymbol P\boldsymbol g_X\|
\quad(\boldsymbol P\boldsymbol g_X\ne0).
\label{eq:app-optimal-weights}
\ee
If a zero intensity response is also required, project $\boldsymbol P\boldsymbol g_V$ orthogonally to $\boldsymbol P\boldsymbol g_I$ before normalizing the weights, whenever the latter vector is nonzero. For equal independent arm shot noises, both normalized readouts have the single-arm PSD. In the equilateral triangle and azimuthally isotropic Rayleigh model the covariance has common diagonal $P_{\rm arm}$ and off-diagonal $P_{\rm cross}$. Each zero-sum readout therefore has PSD $P_\Delta=P_{\rm arm}-P_{\rm cross}$, and the two readouts are uncorrelated. This symmetry justifies the Euclidean norm above for both noise scenarios. Unequal arm noises would require the measured covariance in this subspace.
\par
For a vertical partner, write $\alpha_k=\alpha_0+(k-1)\pi/3$. The single-arm overlaps have the exact azimuthal form
\be
 g_{I,k}=C_0+C_2\cos(2\alpha_k),\qquad g_{V,k}=\kappa\sin(2\alpha_k).
 \label{eq:app-zv-arms}
\ee
The three equally spaced doubled angles satisfy $\sum_k\cos2\alpha_k=\sum_k\sin2\alpha_k=\sum_k\cos2\alpha_k\sin2\alpha_k=0$ and $\sum_k\cos^2 2\alpha_k=\sum_k\sin^2 2\alpha_k=3/2$. Projection removes $C_0$, so the two normalized effective overlaps are
\be
 \widehat\gamma_{I,\mathrm{eff}}^{Zv}=\sqrt{3/2}\,|C_2|,\qquad
 \widehat\gamma_{V,\mathrm{eff}}^{Zv}=\sqrt{3/2}\,|\kappa|.
 \label{eq:app-triangle-effective}
\ee
At leading order $C_2=(3/4)\sin^2\beta$ and $|\kappa|=(\pi fR_\oplus/c)\sin^2\beta$. The projected vectors are orthogonal at any frequency and their norms are independent of $\alpha_0$. The optimal weight for either component thus nulls the other. For a vertical partner, the symmetric channel has normalized overlaps $\widehat\gamma_I^{\Sigma v}=\sqrt{3}\,C_0$ and $\widehat\gamma_V^{\Sigma v}=0$. The two zero-sum channels therefore retain the full circular-polarization response in the symmetric noise model. If all three arm readouts are available with equal, independent shot noise, including $d_\Sigma$ adds $3C_0^2$ to the squared intensity overlap. The ZAIGA intensity thresholds quoted here use the two zero-sum channels.

\subsection{ELGAR paired with ZAIGA}\label{app:elgar-zaiga}

For each ZAIGA arm $k$, first take the ELGAR difference $g_{X,k}=\widehat\gamma_X^{E_1Z_k}-\widehat\gamma_X^{E_2Z_k}$ and then apply \cref{eq:app-optimal-weights}. At low frequency, writing $K=(4\pi fR_\oplus/c)\sin^2(\beta/2)$, one obtains
\begin{align}
 \|\boldsymbol P\boldsymbol g_I\|^2 &\simeq \frac{27}{32}
 \big[(1+\cos^2\beta)^2\cos^2 2\psi+4\cos^2\beta\sin^2 2\psi\big],\\
 \|\boldsymbol P\boldsymbol g_V\|^2 &\simeq \frac{3}{2}K^2\sin^4(\beta/2).
 \label{eq:app-ez-lowf}
\end{align}
The leading polarization norm is independent of the ELGAR angle. We use $\psi=0$ for intensity and $\psi=\pi/4$ for polarization throughout the band and evaluate the full overlaps. For a joint fit, the information on $V$ after marginalizing the intensity is $F_{VV}-|F_{VI}|^2/F_{II}$ when $F_{II}>0$, where $F_{XY}$ is the noise-weighted inner product of the two template responses. At either benchmark bearing the ELGAR arm difference has definite parity under reflection through the great-circle plane. The projected $I$ and $V$ responses therefore occupy orthogonal cosine and sine combinations of the doubled ZAIGA azimuths in the adopted array approximation. A general ELGAR angle does not ensure orthogonality of the projected intensity and polarization vectors. For fixed, noisy data, independent recovery of both components is governed by the rank and conditioning of their noise-weighted response matrix. The table gives single-component thresholds.

%----------------------------------------------------------------
\section{Details of the noise budget}\label{app:noise}

The noise budgets in Sec.~\ref{sec:ggn} are defined at the level of the
detector readout: the differential phase of a vertical gradiometer, the
difference of the two ELGAR arm averages, or a normalized zero-sum ZAIGA
channel. We use one-sided spectra throughout, applying the same readout
combinations to the GW response and the noise covariance.
Appendix~\ref{app:shot} develops the models for atom shot noise and
Rayleigh-wave gravity-gradient noise, while Appendix~\ref{app:single}
presents the resulting noise budgets for individual readouts and detector
pairs. Finally, Appendix~\ref{app:onesite} addresses spatial correlations
and noise mitigation.

\subsection{Atom shot noise and Rayleigh-wave gravity gradients}\label{app:shot}\label{app:ggn-model}
For statistically independent shot, gravity-gradient and residual technical noise contributions, the phase PSD of readout $a$ is
\be
 P^{\rm N}_a(f)\equiv N_{aa}(f)=\dphi_a^2+P^{\rm GGN}_a(f)+P^{\rm tech}_a(f).
 \label{eq:budget}
\ee
Dividing by $|\mathcal T_a|^2$ gives the strain PSD $r_a^2$ of \cref{eq:r-def}. For a single gradiometer, $\gamma_I^{aa}=4/15$ and the noise-equivalent intensity is $(15/4)r_a^2$. An array requires its own effective overlap. Here $P^{\rm tech}_a=0$. We detail below the two noise contributions retained in
our analysis, atom shot noise and gravity-gradient noise
induced by Rayleigh waves.

\paragraph{Atom shot noise.}
For $N_{\rm at}$ uncorrelated atoms detected per shot at fringe contrast $C$, the binomial variance at mid-fringe gives a single-endpoint phase variance $1/(C^2 N_{\rm at})$~\cite{Itano:1993oyw}. For independent shots at repetition rate $f_{\rm rep}$, the white, one-sided PSD integrates to this variance up to $f_{\rm rep}/2$. The endpoint ASD is therefore $\sqrt{2/(C^2 N_{\rm at} f_{\rm rep})}$, and the differential ASD of two independent, identical endpoints is $2/(C\sqrt{N_{\rm at} f_{\rm rep}})$. At unit contrast, the ZAIGA differential phase ASD of $10^{-7}\,\mathrm{rad}/\sqrt{\mathrm{Hz}}$ inferred from the strain forecast of Ref.~\cite{Zhan:2019quq} corresponds in our shot-noise model to a detected rate of $4\times10^{14}$ atoms/s per endpoint. Spin squeezing can also reduce projection noise~\cite{Hosten:2016yho}. We take the differential ASDs in Table~\ref{tab:detector-benchmarks} as inputs. For a zero-delay single diamond,
\be
r_a^{\rm shot}(f)\simeq
 \frac{\delta\phi_a}{2\pi^2 n_a k_aD_a T_a^2 f^2}\quad(fT_a\ll1),
 \qquad \min_f r_a^{\rm shot}=\frac{\delta\phi_a}{2n_a k_aD_a}.
 \label{eq:shot-lowf}
\ee
For ELGAR the extra $2|\sin(2\pi fT_a)|$ in \cref{eq:Q-lw} gives $r_a^{\rm shot}\propto f^{-3}$ at low frequency. Its first maximum in phase response occurs at $1/(3T_a)$, and its blind frequencies are $m/(2T_a)$ for positive integers $m$. For the other case~1 readouts the corresponding frequencies are $1/(2T_a)$ and $m/T_a$.

\paragraph{Rayleigh-wave gravity gradients.}
Following Refs.~\cite{Badurina:2021rgt,Badurina:2022ngn}, we describe the
ambient seismic field as an isotropic superposition of uncorrelated
fundamental-mode Rayleigh waves in a homogeneous half-space, with speed $c_R$
and wavenumber $k_R=2\pi f/c_R$, and take the PSD of the vertical surface
displacement, $S_z(f)\equiv\xi_z^2(f)$, from Peterson's New Low-Noise Model (NLNM) or New High-Noise Model (NHNM)~\cite{Peterson:1993nlnm}. We use $c_R=3~{\rm km\,s^{-1}}$, within the
$2$--$4~{\rm km\,s^{-1}}$ range of continental Rayleigh waves in this
band \cite{Harms:2013raa}, so that the wavelength
$\lambda_R=c_R/f$ runs from 3~km at 1~Hz to 300~km at $0.01$~Hz.

A Rayleigh wave perturbs the gravitational potential in two ways, through the
displacement of the free surface and through the compression of the rock
below it, and the two contributions partially cancel. At depth $z>0$ the
accelerations along the propagation direction $\hat{\bm p}$ and along the
vertical have magnitudes $2\pi G\rho_0\,\xi_z\,|\mathcal{D}_{\rm h}(k_Rz)|$ and
$2\pi G\rho_0\,\xi_z\,|\mathcal{D}_{\rm v}(k_Rz)|$, with~\cite{Harms:2015zma,Badurina:2022ngn}
\be
\mathcal{D}_{\rm h}(y)=\frac{(1+\zeta)\,e^{-y}-2\,e^{-q_Py}}{\zeta-q_P},
\qquad
\mathcal{D}_{\rm v}(y)=-\frac{d\mathcal{D}_{\rm h}}{dy}
=\frac{(1+\zeta)\,e^{-y}-2q_P\,e^{-q_Py}}{\zeta-q_P}.
\label{eq:depth}
\ee
Here $\rho_0$ is the rock density, $q_P=(1-c_R^2/c_P^2)^{1/2}$,
$q_S=(1-c_R^2/c_S^2)^{1/2}$ and $\zeta=(q_P/q_S)^{1/2}$, with $c_{P,S}$ the
compressional and shear speeds. For a Poisson ratio of $0.25$ one has
$q_P\simeq0.84749$, $q_S\simeq0.39332$ and $\zeta\simeq1.46789$. The numerical noise budgets use the rounded inputs $q_P=0.85$, $q_S=0.39$ and their ratio in $\zeta=\sqrt{q_P/q_S}$. At the surface
$\mathcal{D}_{\rm h}(0)=(\zeta-1)/(\zeta-q_P)\equiv\gamma_0\simeq0.75$, the
familiar reduction factor of surface detectors~\cite{Harms:2015zma}.

A gradiometer responds to the difference $\Delta a_a$ of the acceleration
along its baseline between its two ensembles. For far-minus-near acceleration projected along the baseline, geodesic deviation gives $\Delta a_a=D_a\ddot h_{ij}\hat u_a^i\hat u_a^j/2$. In the normalization of \cref{eq:Q-lw} and~\eqref{eq:ai-phase} the equivalent strain magnitude is $2|\Delta a_a|/(\omega^2D_a)$. We absorb the common overall sign into the seismic response kernels below.

The strain-referred response of gradiometer $a$ to a wave of unit surface
displacement traveling along $\hat{\bm p}(\vartheta)$ is therefore
\begin{align}
\mathcal R_a(\vartheta)&=\frac{4\pi G\rho_0}{\omega^2D_a}\,
\mathcal{D}_{\rm h}(k_Rz_a)\,(\hat{\bm p}\!\cdot\!\uh_a)\,
\big[e^{ik_RD_a\,\hat{\bm p}\cdot\uh_a}-1\big]\,
e^{ik_R\hat{\bm p}\cdot{\bm x}_a}
&&\text{(horizontal)},\nonumber\\
\mathcal R_a(\vartheta)&=\frac{4\pi G\rho_0}{\omega^2D_a}\,
\big[\mathcal{D}_{\rm v}(k_Rz_{a})-\mathcal{D}_{\rm v}(k_Rz_{a}+k_RD_a)\big]\,
e^{ik_R\hat{\bm p}\cdot{\bm x}_a}
&&\text{(vertical)},
\label{eq:T}
\end{align}
for a horizontal gradiometer with baseline direction $\uh_a$, near end at
${\bm x}_a$ and depth $z_a$, and for a vertical gradiometer in a shaft at
${\bm x}_a$ with its upper ensemble at depth $z_a$. We omit a relative phase
of $\pi/2$ between horizontal and vertical accelerations, which does not
affect the readout auto-powers used here. This phase must be restored for a complex horizontal--vertical environmental cross-spectrum. Since waves from different
directions are uncorrelated, the GGN contribution to the noise spectra of
\cref{eq:noise-corr} is
\be
N^{\rm GGN}_{ab}(f)=\mathcal T_a(f)\mathcal T_b(f)^* S_z(f)
 \left\langle\mathcal R_a(\vartheta)\mathcal R_b(\vartheta)^*\right\rangle_\vartheta,
 \qquad P_a^{\rm GGN}=N^{\rm GGN}_{aa},
 \label{eq:Pij}
\ee
where the average is over propagation directions. Any linear combination of
strain-referred outputs, $\sum_ac_a\,s_a/\mathcal{T}_a(f)$, has the response
$\sum_ac_a\,\mathcal R_a$. The diagonal elements of \cref{eq:Pij} enter
the budget of \cref{eq:budget}, and the off-diagonal ones give the correlations
discussed in Appendix~\ref{app:onesite}.

For a single gradiometer,
$r_a^{\rm GGN}=\xi_z\,\langle|\mathcal R_a|^2\rangle_\vartheta^{1/2}$ gives
\begin{align}
r^{\rm GGN}_{\rm v}&=\frac{4\pi G\rho_0\,\xi_z}{\omega^2D}\,
  \big|\mathcal{D}_{\rm v}(k_Rz)-\mathcal{D}_{\rm v}(k_Rz+k_RD)\big|,\nonumber\\
r^{\rm GGN}_{\rm h}&=\frac{4\pi G\rho_0\,\xi_z}{\omega^2D}\,
  \big|\mathcal{D}_{\rm h}(k_Rz)\big|\,
  \big[1-J_0(k_RD)+J_2(k_RD)\big]^{1/2}.
\label{eq:ggn}
\end{align}
When the baseline and the depth are small compared with the wavelength, these
reduce to \cref{eq:ggn-lowf}, with $\omega=2\pi f$ and
\be
\kappa_{\rm v}=\frac{1+\zeta-2q_P^2}{\zeta-q_P}\simeq1.66,
\qquad
\kappa_{\rm h}=\sqrt{\tfrac38}\;\gamma_0\simeq0.46,
\label{eq:kappa}
\ee
for vertical and horizontal gradiometers. The vertical value is the larger
one because, inside the rock, the local density perturbation contributes to
$\partial_z\delta a_z$ through Poisson's equation.

Equation~\eqref{eq:ggn-lowf} also displays the frequency dependence of GGN.
The acceleration $2\pi G\rho_0\,\xi_z$ produced by a wave of surface amplitude
$\xi_z$ does not depend on its frequency. The gradient across the baseline
brings one factor of $k_R=\omega/c_R$, and the conversion to strain divides
by $\omega^2$, so that
\be
r^{\rm GGN}(f)\;\propto\;\frac{\xi_z(f)}{f}\,.
\label{eq:ggn-scaling}
\ee
In the near-surface, long-wavelength limit, a locally white acceleration spectrum gives $r^{\rm GGN}\propto f^{-3}$. At higher frequency the exact depth functions and endpoint phase difference must be retained. The scale $k_R D=1$ is reached near 0.48\,Hz for a 1\,km separation and near 0.029\,Hz for an individual 16.3\,km ELGAR gradiometer. A horizontal array has an additional response from its arm geometry and spacing.

\subsection{Noise budgets for individual readouts and detector pairs}\label{app:single}\label{app:pairs}

\begin{figure}[htbp]
\centering\includegraphics[width=\linewidth]{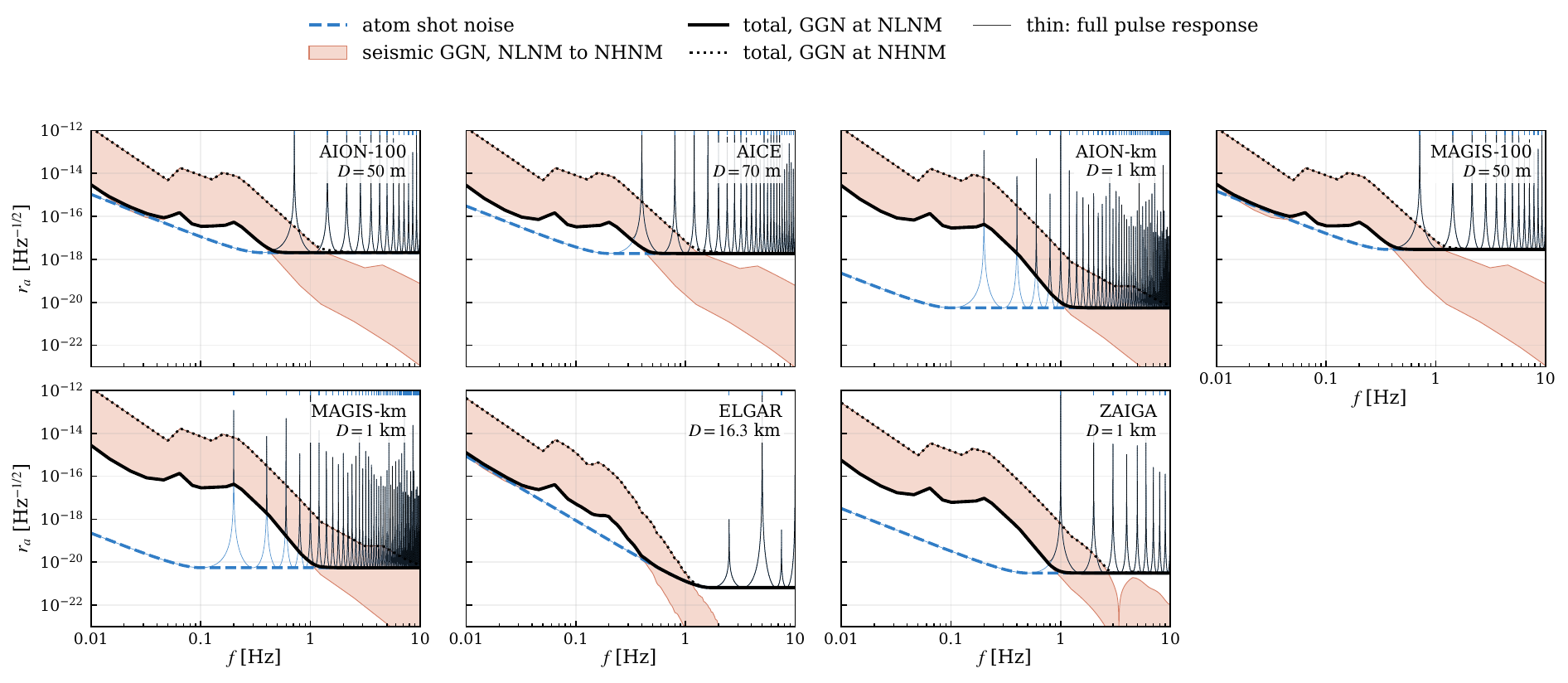}
\caption{Single-readout strain ASDs in case~1. Blue ticks at the top of each panel mark the pulse-response nulls. Dashed blue gives the shot-noise envelope, and the salmon band spans the Rayleigh-only NLNM and NHNM ASDs. Thick solid and dotted black curves include shot noise and the corresponding seismic model. Thin curves show the fixed-sequence noise used in the sensitivity integrals. $D$ is the sampling separation of a single gradiometer. ELGAR includes both arm averages and ZAIGA uses a normalized zero-sum channel.}
\label{fig:budget-single}
\end{figure}

%\paragraph{Individual readouts.}
We now combine these noise contributions to assess their
impact on the sensitivity of individual readouts and
detector pairs. Figure~\ref{fig:budget-single} gives the calibrated readout noise. The model holds the upper vertical sampling point at the surface and the lower point at depth $D=L/2$ in case~1. The horizontal depths are 300\,m for ELGAR and 200\,m for ZAIGA. These fixed points approximate an extended fountain. When $k_R W$ is appreciable, the local acceleration varies across a trajectory. Forecasting a particular launch would require integrating the acceleration along both packet paths with the pulse sensitivity function. In the low-frequency limit of a single three-pulse gradiometer,
\be
\frac{r_a^{\rm GGN}}{r_a^{\rm shot}}\simeq
 \kappa_a \frac{2\pi G\rho_0}{c_R}
 \frac{n_a k_aD_aT_a^2}{\delta\phi_a}\,\omega\,\xi_z(f),
\quad \pi f T_a,\ k_R D_a,\ k_Rz_a\ll1 .
\label{eq:ratio}
\ee

For the smooth curves we use the full phase response up to its first maximum and hold its magnitude at that maximum above it. The resulting shot-noise envelope gives the lowest ASD attainable at a response peak. In a pair we form this envelope separately for each readout, then combine the two budgets. The thin curves and all sensitivity integrals retain the fixed-sequence response, including the loss of information at each null. Table~\ref{tab:noise-budget} gives the resulting local noise levels and envelope crossovers.

\begin{table}[htbp]
\centering\small\setlength{\tabcolsep}{4pt}
\begin{tabular}{@{}lrrrrrrr@{}}\toprule
&$f_{\rm pk}$&$\min r^{\rm shot}$&$r^{\rm shot}_{0.1}$&$r^{\rm GGN}_{0.1}$&$r^{\rm GGN}_{0.1}/r^{\rm shot}_{0.1}$&\multicolumn{2}{c}{$f_\times$ (Hz)}\\
\cmidrule(l){7-8}
Readout&(Hz)&&&&&NLNM&NHNM\\\midrule
% BEGIN computed readout rows
AION-100 & 0.357 & $2.05\times10^{-18}$ & $1.13\times10^{-17}$ & $3.23\times10^{-17}$ & 2.9 & 0.43 & 1.35 \\
AICE & 0.200 & $1.87\times10^{-18}$ & $3.74\times10^{-18}$ & $3.23\times10^{-17}$ & 8.6 & 0.44 & 1.39 \\
AION-km & 0.100 & $5.50\times10^{-21}$ & $5.50\times10^{-21}$ & $2.87\times10^{-17}$ & $5.2\times10^{3}$ & 1.08 & 9.57 \\
MAGIS-100 & 0.357 & $2.90\times10^{-18}$ & $1.60\times10^{-17}$ & $3.23\times10^{-17}$ & 2.0 & 0.40 & 1.20 \\
MAGIS-km & 0.100 & $5.50\times10^{-21}$ & $5.50\times10^{-21}$ & $2.87\times10^{-17}$ & $5.2\times10^{3}$ & 1.08 & 9.57 \\
ELGAR & 1.667 & $6.55\times10^{-22}$ & $8.62\times10^{-19}$ & $4.95\times10^{-18}$ & 5.7 & 0.39 & 1.13 \\
ZAIGA & 0.500 & $3.10\times10^{-21}$ & $3.25\times10^{-20}$ & $6.07\times10^{-18}$ & $1.9\times10^{2}$ & 0.92 & 2.71 \\
% END computed readout rows
\bottomrule\end{tabular}
\caption{Case~1 noise budgets. $f_{\rm pk}$ is the first phase-response maximum. ASDs are in $\mathrm{Hz}^{-1/2}$, and the subscript $0.1$ denotes 0.1\,Hz. The GGN column and the ratio at 0.1\,Hz use the NLNM. For each seismic model, $f_\times$ is the upper edge of the last interval in 0.01--10\,Hz where the seismic ASD exceeds the shot-noise envelope. The full-response peaks and the depth-dependent seismic notches can produce additional crossings.}
\label{tab:noise-budget}
\end{table}
For the common km noise assumption, the local ratio at 0.1\,Hz is about $5.2\times10^3$ for either km vertical readout. A residual fraction smaller than its reciprocal brings the seismic ASD below shot noise at that frequency. Recovering a broadband threshold to a specified accuracy requires reintegrating the residual noise over frequency. The Peterson models span different seismic environments. Site measurements must determine which spectrum and directional distribution to use. Atmospheric gravity noise is an additional contribution for vertical detectors~\cite{Carlton:2024lqr}.

\par The last term of \cref{eq:budget} collects the instrumental noise that
the gradiometer suppresses but does not eliminate. It includes laser
frequency noise, which for two-photon transitions is not fully common to the
two ensembles because of the light travel time across the baseline, and
which is absent at leading order for single-photon clock
transitions~\cite{Graham:2012sy}. It also includes the motion of the optics
that couples through wavefront distortions and beam pointing, the jitter of
the initial position and velocity of the atom clouds, which couples to the
gravity gradient and to the rotation of the Earth, and magnetic-field and
atom-interaction shifts. The design studies set requirements that keep each
of these below the atom shot noise in the detection
band~\cite{Badurina:2019hst,MAGIS-100:2021etm,Canuel:2019abg,Zhan:2019quq},
and we set $P^{\rm tech}_a=0$. Our budget is therefore the sum of shot noise
and GGN.

%\paragraph{Detector pairs.}
For independent shot noise in the chosen channels, the noise spectra of \cref{eq:noise-corr} are
\be
  N_{ab}(f)=\delta_{ab}\,\dphi_a^2+N^{\rm GGN}_{ab}(f).
  \label{eq:Nab}
\ee
The shot noise is diagonal, whereas GGN has off-diagonal elements wherever
two gradiometers respond to the same seismic field. At one site the off-diagonal seismic spectrum can be comparable to the geometric mean of the two seismic auto-spectra and can bias the GW cross-spectrum. For two distant sites with uncorrelated noise,
$N_{ab}=0$ and the cross-spectrum measures $C_{ab}$ without bias.
The noise does not disappear, however. In a band of width $\Delta f$ it sets
the variance of the measured cross-spectrum~\cite{Allen:1997ad,Romano:2016dpx},
\be
\sigma_{ab}^2=\frac{P^{\rm N}_a\,P^{\rm N}_b}{2\,\tobs\,\Delta f},
\label{eq:var}
\ee
which is the content of \cref{eq:rho--} and leads to
\cref{eq:pair-budget}: the noise budget of a pair is the product
$r_ar_b$ of the single-detector budgets, or the geometric mean
$(r_ar_b)^{1/2}$ as an ASD.
The model includes both local noise terms at each detector, so that $r_a^2r_b^2=[(r_a^{\rm shot})^2+(r_a^{\rm GGN})^2][(r_b^{\rm shot})^2+(r_b^{\rm GGN})^2]$. Each site can limit the weight of a frequency bin. A single crossover is generally inadequate for a fixed pulse sequence with repeated nulls. The weak-signal variance in \cref{eq:var} applies to the real, phase-calibrated cross-spectrum.

\begin{figure}[htbp]
\centering\includegraphics[width=\linewidth]{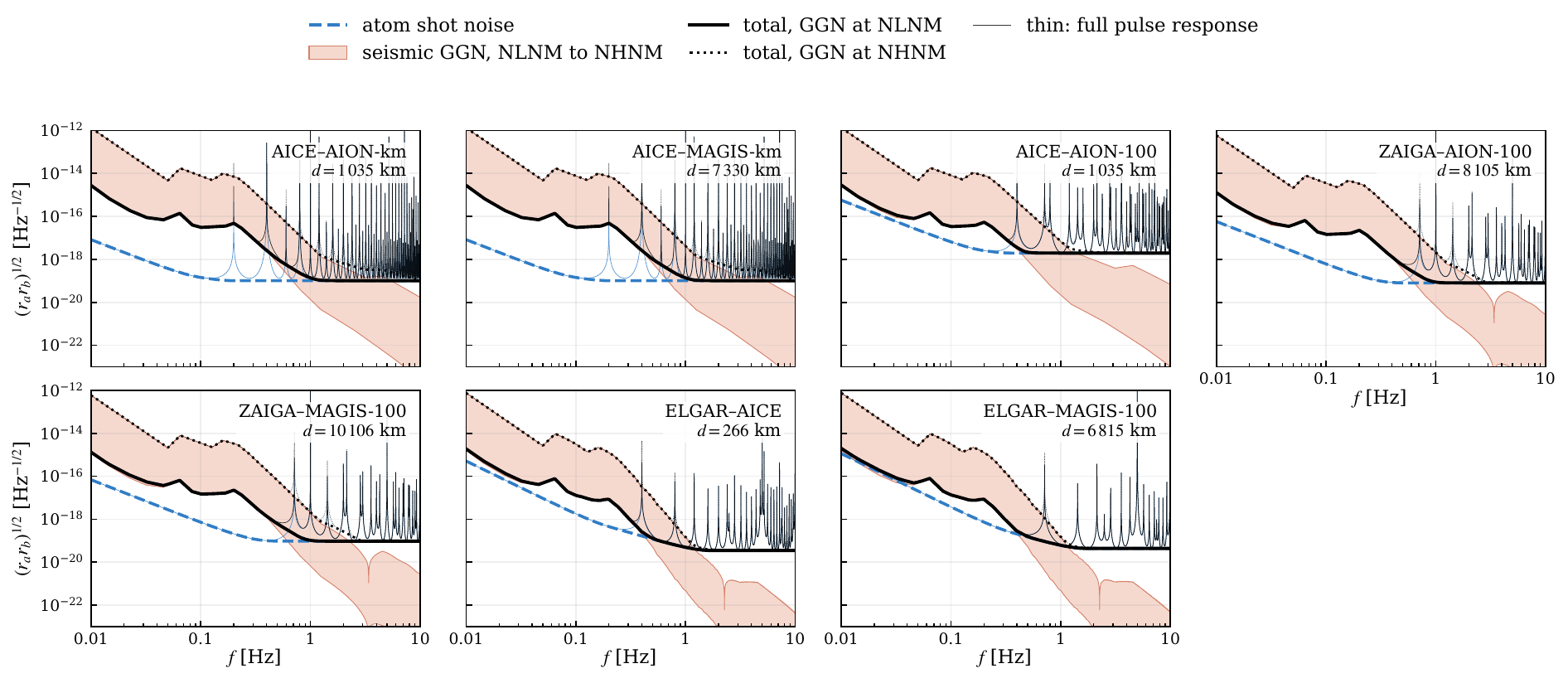}
\caption{Geometric mean $(r_a r_b)^{1/2}$ for the seven mixed-scale or shorter pairs in Table~\ref{tab:scen}. Distances $d$ are GW chord lengths on the adopted spherical Earth. Shading and line conventions follow Fig.~\ref{fig:budget-pairs}. The thick total curves include the mixed shot and seismic terms from the two instruments.}
\label{fig:budget-pairs-ext}
\end{figure}

\subsection{Spatial correlations and mitigation}\label{app:onesite}\label{app:distant}\label{app:mitigation}

\begin{figure}[htbp]
\centering\includegraphics[width=\linewidth]{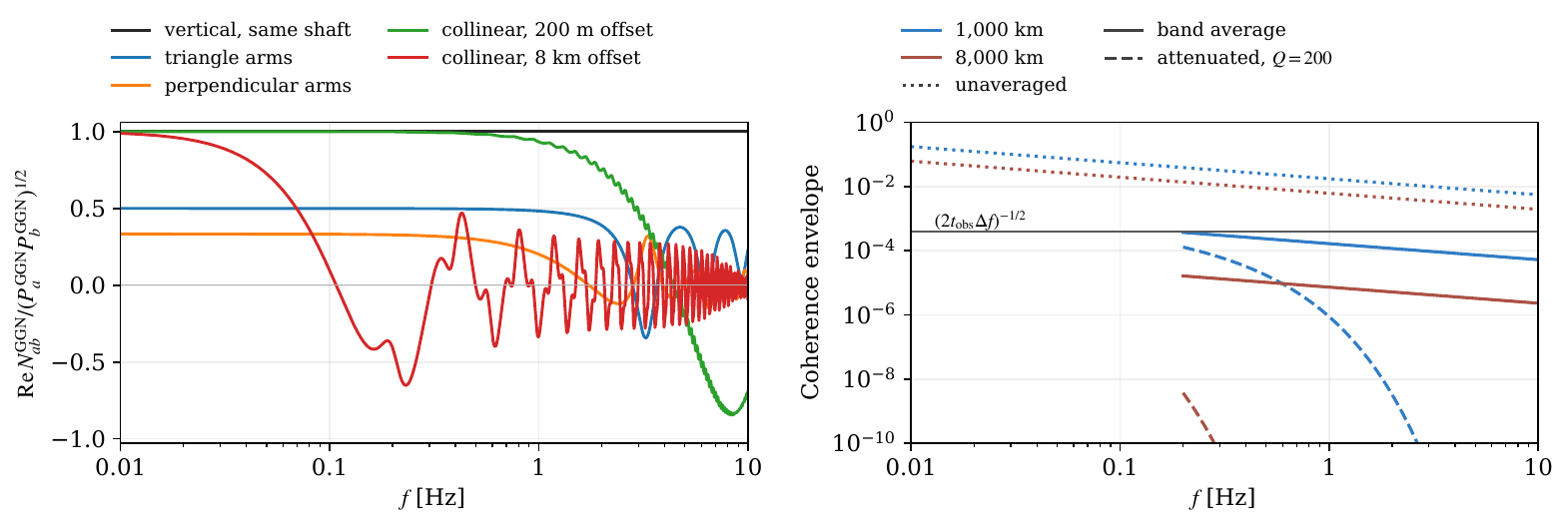}
\caption{Rayleigh coherence in the homogeneous half-space model. The left panel gives the signed real coherence for identical vertical gradiometers in a common shaft, horizontal 1\,km arms at $60^\circ$ or $90^\circ$ sharing a vertex, and collinear 16.3\,km gradiometers offset by 200\,m or 8\,km. The right panel shows the diffuse-field asymptotic envelope (dotted) at surface distances of 1000 and 8000\,km. Solid and dashed curves give the 0.1\,Hz band-average envelope without attenuation and with $Q_{\rm seis}=200$, respectively, for $f\geq0.2$\,Hz. We set the directional factor to unity for illustration. The horizontal line is the one-year statistical scale.}
\label{fig:ggn-corr}
\end{figure}

%\paragraph{Correlations within a site.}
Gradiometers at the same site can share a substantial fraction of their gravity noise. In the long-wavelength limit two horizontal
baselines at an angle $\alpha$ have the coherence 
\be
\frac{\big|N_{ab}^{\rm GGN}\big|}{\big(P_{a}^{\rm GGN}P_{b}^{\rm GGN}\big)^{1/2}}
\;\longrightarrow\;
\frac{\big\langle(\hat{\bm p}\!\cdot\!\uh_a)^2
(\hat{\bm p}\!\cdot\!\uh_b)^2\big\rangle_\vartheta}
{\big\langle(\hat{\bm p}\!\cdot\!\uh_a)^4\big\rangle_\vartheta}
=\frac{1+2\cos^2\!\alpha}{3},
\label{eq:coh}
\ee
that is, $1$ for parallel baselines, $1/2$ for the arms of an equilateral
triangle, and $1/3$ for perpendicular arms. Vertical gradiometers that share
a shaft are an extreme case. Apart from a common horizontal phase, their directional kernel is constant in this isotropic, fundamental-mode model. The vertical covariance has rank one and the magnitude of the coherence is unity wherever both responses are nonzero. For two vertical shafts a horizontal distance $d$ apart the planar diffuse-field coherence is $J_0(k_Rd)$. Figure~\ref{fig:ggn-corr} illustrates the local and distant limits.

Local Rayleigh correlations can bias a single-site cross-spectrum. At the same time their spatial structure can help distinguish a tidal GW from a seismic gradient~\cite{Badurina:2022ngn,Chaibi:2016dze}. We include these correlations in the array auto-spectra before forming any distant-pair sensitivity. For ZAIGA the normalized difference has PSD $P_{\rm arm}-P_{\rm cross}$, half the single-arm seismic power in the long-wavelength limit of \cref{eq:coh}. For each ELGAR arm, the averaged single-gradiometer kernel is multiplied by $N^{-1}\sum_{m=0}^{N-1}\exp(im k_R\delta\,\hat{\bm p}\cdot\uh)$ with $N=80$ and $\delta=200$\,m. We subtract the two arm kernels before averaging their squared magnitude over azimuth. The independent shot noise of each average decreases as $N^{-1/2}$ in amplitude. We next examine how gravity-gradient noise is correlated
within and between detector sites, its implications for
stochastic GW searches, and possible strategies for its
mitigation.

\paragraph{Correlations between sites.}
In this model the dominant gravitational coupling is local to each instrument. Seismic correlations between distant sites can nevertheless induce a noise cross-spectrum~\cite{Janssens:2022tdj,Janssens:2024jln}. For an azimuthally diffuse planar wave field and $k_R\ell_{ab}\gg1$, stationary phase gives the following characteristic oscillatory term. Here $d=\ell_{ab}$ denotes the surface path used for the seismic phase, distinct from the GW chord.
\be
\Gamma_{ab}\equiv
\frac{N^{\rm GGN}_{ab}}{\big(P_{a}^{\rm GGN}P_{b}^{\rm GGN}\big)^{1/2}}
\simeq g_{ab}\,\Big(\frac{2}{\pi k_Rd}\Big)^{1/2}
\cos\!\Big(\frac{2\pi fd}{c_R}-\frac{\pi}{4}\Big),
\label{eq:ggn-coh}
\ee
where the order-unity directional coefficient and a possible phase shift depend on the response of each baseline. For isotropic point sampling the result reduces asymptotically to $J_0(k_Rd)$. Frequency averaging can further suppress a smoothly weighted diffuse term. For a rectangular band of width $\Delta f$, many oscillations and slowly varying prefactors, an illustrative envelope for unit directional coefficient is
\be
|\bar\Gamma_{ab}|\lesssim\Big(\frac{2}{\pi k_Rd}\Big)^{1/2}
\min\!\left(1,\frac{c_R}{\pi\,d\,\Delta f}\right)e^{-\pi fd/(Q_{\rm seis}c_R)},
\label{eq:ggn-coh-avg}
\ee
where the last factor accounts for anelastic attenuation with quality factor
$Q_{\rm seis}$. A correlated component biases the measurement by less than
its statistical error if
\be
|\bar\Gamma_{ab}|\,
\bigg(\frac{P_{a}^{\rm GGN}P_{b}^{\rm GGN}}
{P^{\rm N}_a\,P^{\rm N}_b}\bigg)^{1/2}
<\big(2\,\tobs\,\Delta f\big)^{-1/2},
\label{eq:criterion}
\ee
under the same narrow-band, weak-signal assumptions as \cref{eq:var}. At one year and $\Delta f=0.1$\,Hz the statistical scale is $4.0\times10^{-4}$. A directional disturbance near broadside can carry much less delay than $d/c_R$. Distinct-site auto-spectra alone therefore do not demonstrate that the environmental bias is small. In particular, Rustrel--CERN is separated by only about 266\,km. The phase-calibrated, template-weighted test of Sec.~\ref{sec:ggn} is the relevant check with coincident measurements.

Localized microseism sources and teleseismic correlations can be studied with seismometers and time-shifted data~\cite{Harms:2015zma,Boue:2013}. Such measurements constrain the amplitude and phase of the projected contaminant, including geometries for which the simple diffuse estimate is inapplicable. A further issue is environmental noise other than gravity. Global magnetic
fields propagate at the speed of light, arrive at the GW lags, and are the
leading correlated-noise concern for networks of laser
interferometers~\cite{Thrane:2013npa}. Their sub-Hz counterparts would enter
through the magnetic sensitivity of the atomic transition and would have to
be budgeted separately.
\paragraph{Mitigation.}
If a subtraction scheme leaves a fraction $\epsilon_a(f)$ of the original seismic ASD, its contribution to $r_a^2$ is $\epsilon_a^2(r_a^{\rm GGN})^2$. The local factors multiply in $r_ar_b$ where seismic noise dominates both instruments. The gain for a stochastic search follows by reintegrating \cref{eq:pair-budget}. The amplitude ratio in Table~\ref{tab:noise-budget} gives the suppression required at one frequency. Auxiliary seismometers can predict the gravity-gradient component through a Wiener filter~\cite{Harms:2013raa,Harms:2015zma,Harms:2015zaa}. Tests with tiltmeters illustrate the role of sensor placement and local correlations~\cite{Coughlin:2018krw,Koley:2023okf}. Auxiliary atom interferometers along a shaft can also sample the depth profile~\cite{Badurina:2022ngn}. When $k_RD_a\ll1$, the leading change in acceleration is linear in separation, as for a GW. The curvature of the depth profile becomes relevant near $c_R/(2\pi D_a)$, or 0.48\,Hz for $D_a=1$\,km. Long horizontal arrays exploit the spatial phase variation across the instrument~\cite{Chaibi:2016dze,Canuel:2019abg,Palassoe:2025squ}. Depth attenuates the surface-wave contribution on the scale $k_Rz\sim1$. Site-specific seismic, atmospheric and body-wave measurements are needed to extend the Rayleigh budget to a particular facility~\cite{Junca:2019xvh,Canuel:2020cxs,Carlton:2024lqr}.

\end{document}